\RequirePackage{fix-cm}
\RequirePackage{amsthm}
\documentclass[pdflatex,sn-mathphys-num]{sn-jnl}

\usepackage{graphicx}
\usepackage{amsmath,amssymb,amsfonts}

\usepackage{booktabs}
\usepackage{array}
\usepackage{xcolor}
\usepackage{enumitem}

\hypersetup{bookmarksdepth=subsection,colorlinks=true,linkcolor=blue!50!black,citecolor=blue!50!black,urlcolor=blue!50!black}

\theoremstyle{thmstyleone}
\newtheorem{theorem}{Theorem}
\newtheorem{lemma}{Lemma}
\newcommand{\Cq}{C_q}
\newcommand{\ka}{\kappa_\alpha}
\newcommand{\eps}{\varepsilon}
\begin{document}

\title[Quantum versus classical solvers for real sparse linear systems]{Quantum versus Classical
Solvers for Real Sparse Linear Systems: A Benchmark with Measured Classical Costs}

\author*[1,2]{\fnm{Md Symum} \sur{Hossain}}\email{symum.h@kaist.ac.kr}
\author[1]{\fnm{Md Forhad} \sur{Rabbi}}\email{frabbi-cse@sust.edu}
\author[2]{\fnm{Kyunghwan} \sur{Choi}}\email{kh.choi@kaist.ac.kr}

\affil[1]{\orgdiv{Department of Computer Science and Engineering},
\orgname{Shahjalal University of Science and Technology},
\orgaddress{\city{Sylhet}, \postcode{3114}, \country{Bangladesh}}}
\affil[2]{\orgdiv{Cho Chun Shik Graduate School of Mobility},
\orgname{Korea Advanced Institute of Science and Technology (KAIST)},
\orgaddress{\city{Daejeon}, \postcode{34051}, \country{Republic of Korea}}}

\abstract{\unboldmath A quantum computer can prepare a quantum state that holds the solution of a sparse linear
system $Ax=b$, in time that grows only with the logarithm of its size. The first method is
due to Harrow, Hassidim and Lloyd (HHL). On paper this is an exponential speedup. In
practice it needs four things: a matrix that can be loaded cheaply, a small condition
number, a use for the quantum state itself, and a win against the best classical method. To
test this, we start from all 498 matrices of the Matrix Market collection, give a reason for
every exclusion, and keep 294 nonsingular systems. For each one, we measure the cheapest of
up to 13 classical solvers and compare it with the modelled cost of a near-optimal quantum
solver. The assumptions mostly favour the quantum side. Textbook formulas predict a quantum
advantage on 19\% to 82\% of these matrices. With measured classical costs, the share is
16--17\% if one gate costs as much as one classical operation, and 6\% if it costs
100. With matrix entries looked up in a table, the quantum solver is estimated to be
at least 200 times slower on all 294 matrices, in all 15 scenarios. For growing Poisson
problems at fixed accuracy, no practical crossover exists without preconditioning. With a quantum
preconditioner, we project a crossover near $10^8$ to $10^{10}$ unknowns, but only when the matrix entries come from a formula, only a few output numbers are needed, and the problem truly needs such a fine grid. All code and data are open.
}


\maketitle

\section{Introduction}
\label{sec:intro}

An engineer may design a bridge, study the air flow over a wing or plan a power grid. In each case, the computer
has to do the same task in the end: solve a linear system $Ax=b$. The matrix $A$ is usually very large but \emph{sparse}, which means that almost all
of its entries are zero. Many scientific programs spend a large part of their time on
such systems. So a much faster method would be very useful.

In 2009, Harrow, Hassidim and Lloyd (HHL) gave a quantum algorithm for this
task~\cite{Harrow2009}. It prepares a quantum state that holds the solution $x=A^{-1}b$. Its
time grows only with the logarithm of the number of unknowns $N$, as long as the matrix is
sparse and its \emph{condition number} $\kappa$ stays small. This number tells how difficult
the system is. Later algorithms reduced the dependence on the required
accuracy~\cite{Childs2017}. They also brought the dependence on $\kappa$ down to linear, which
is the best possible in general~\cite{Costa2022}. A classical solver computes all $N$ numbers
of the solution, so its cost grows at least in proportion to $N$. A cost that grows like $\log N$ then looks like an exponential speedup.

\paragraph{The question.}
The speedup is real only if four conditions hold at the same time. The first three are a
short form of the warnings given by Aaronson~\cite{Aaronson2015}. The fourth is a rule for
every claim of a speedup, and he stresses it too:
\begin{enumerate}[label=(\arabic*),leftmargin=*,itemsep=1pt]
\item the matrix and the right-hand side can be loaded into the quantum computer cheaply;
\item the condition number is small;
\item a quantum state, and not a list of numbers, is enough as an answer;
\item the comparison is made with the best classical method available, and not with a formula
  from a textbook.
\end{enumerate}
These conditions are well known. But knowing them does not tell us how often they hold.
Some earlier works study one application in depth~\cite{Scherer2017} or estimate resources
from cost formulas~\cite{Tu2025}. Baglio~\cite{Baglio2026} gives a test that says when an
advantage is possible at all. He applies it to power grids, where he also counts the classical
work, and to a few other problems. Two recent works look at many instances:
Lefterovici et al.~\cite{Lefterovici2026} count the queries of four quantum solvers, and
Shetty et al.~\cite{Shetty2026} compare runtime formulas on 50 families of graphs. Neither of these two measures the classical solvers. So a simple question
is still open for a broad set of real matrices: \emph{will a quantum computer be faster on the
linear systems that I actually have?}

\paragraph{What we do.}
We answer this question in three steps. First, we ask what theory already decides
(Section~\ref{sec:theory}). Second, we take the complete Matrix Market
collection~\cite{Boisvert1997}, a public library of matrices from real applications that
has been in use for about three decades. We do not select matrices by hand: we begin with
all 498 of them and record why a matrix is removed. On each of the remaining 294 matrices we
\emph{measure} the cheapest classical solver. We compare it with the \emph{modelled} cost of
a near-optimal quantum solver, first in gates and then in seconds. Third, we let the
problem grow, using the Poisson equation, and include a quantum solver with a
preconditioner. Where a choice is open, we almost always decide in favour of the quantum side. If the quantum solver loses even then, the loss is strong evidence.

\paragraph{Contributions.}
We do not propose a new quantum algorithm. Our contribution is a careful comparison:
\begin{enumerate}[label=(\arabic*),leftmargin=*,itemsep=1pt]
\item \emph{A benchmark on a complete collection}, with a reason for each excluded matrix,
  up to 13 measured classical solvers per matrix, and five models of the quantum cost.
\item \emph{A theoretical filter} for elliptic problems. It tells when a quantum speedup over
  multigrid is impossible, and which of these limits a quantum preconditioner can remove. For
  data loaded from a table, we turn known bounds into a theorem.
\item \emph{A comparison in time, not only in gates}, for the real matrices and for growing
  Poisson problems, with and without a quantum preconditioner.
\item \emph{A check of the quantum model itself} with simulated circuits, and open code
  behind every number and figure of this paper.
\end{enumerate}

\paragraph{The findings in brief.}
\begin{enumerate}[label=(\arabic*),leftmargin=*,itemsep=1pt]
\item \emph{The way of comparing decides the answer.} For the same 294 matrices, textbook
  formulas predict a quantum advantage on anything between 19\% and 82\% of them.
  With measured classical costs, the share is 16--17\%.
\item \emph{In gates, the quantum solver wins on a minority}, even if one gate costs only as much
  as one classical operation. Most of these matrices have a small condition number: 39 of the
  47 matrices with $\kappa<1000$ are wins, but only 7 of the other 247.
\item \emph{In seconds, it wins on none}, if the entries are looked up in a table. The
  quantum solver is estimated to be at least 200 times slower on every matrix.
\item \emph{A route remains, but it is narrow.} It needs
  entries given by a formula, a quantum preconditioner, only a few output numbers, a fixed accuracy, and data that really need about $10^8$ to $10^{10}$ unknowns.
\end{enumerate}

\paragraph{Organisation.}
Section~\ref{sec:problem} explains what a quantum linear solver delivers and where its cost
comes from. Section~\ref{sec:theory} gives the theoretical limits,
Section~\ref{sec:methods} the methods and Section~\ref{sec:results} the results.
Section~\ref{sec:discussion} discusses them and Section~\ref{sec:conclusion} concludes. Appendix~\ref{app:terms}, explains
the technical terms in simple words.

\section{What a quantum linear solver delivers, and what it costs}
\label{sec:problem}

The whole paper rests on three facts. This section explains them. Only basic linear algebra is
needed.

\subsection{The answer is a quantum state}
A classical solver returns all $N$ entries of $x$. A quantum linear solver returns the
\emph{quantum state} $|x\rangle=x/\|x\|$, that is, the solution scaled to length one and
stored in only $n=\lceil\log_2N\rceil$ qubits. This compact storage has a price: the state
cannot simply be printed. Each measurement destroys it and reveals only a little. We
therefore separate three tasks:
\begin{enumerate}[label=(\arabic*),leftmargin=*,itemsep=1pt]
\item the state itself, which is useful only as the input of a further quantum computation;
\item one number computed from $x$, for example an average or an energy;
\item the full vector $x$.
\end{enumerate}
One classical solve gives the full vector, and from it any number. One quantum run gives only
the state; the other two tasks need many runs.

\subsection{The cost has three factors}
The cost of a quantum linear solver can be written as a product~\cite{Baglio2026},
\begin{equation}
T_{\mathrm q}=Q\cdot C_{\mathrm{BE}}\cdot R .
\label{eq:factor}
\end{equation}
Think of a student who prepares an answer from a library book. $Q$ is how many times the
book has to be opened. $C_{\mathrm{BE}}$ is the effort of finding one page. $R$ is how many
times the whole work has to be repeated before the answer is known. The famous
$\log N$ is only a part of the second factor.

\paragraph{How often: the queries $Q$.}
A quantum algorithm uses $A$ through a \emph{block encoding}. This is a quantum circuit that
contains $A/\alpha$ as one block of a larger unitary matrix. The number $\alpha\ge\|A\|_2$
scales the matrix down so that it fits. One use of this circuit is one \emph{query}. The algorithm then does not
see the condition number of $A$ but one that is at least as large,
\begin{equation}
\ka=\frac{\alpha}{\sigma_{\min}}\;\ge\;\kappa=\frac{\sigma_{\max}}{\sigma_{\min}},
\label{eq:ka}
\end{equation}
where $\sigma_{\max}$ and $\sigma_{\min}$ are the largest and the smallest singular values of
$A$. In the worst case over all matrices, a quantum solver needs $Q=\Omega(\ka)$
queries~\cite[Chapter 18]{Dalzell2023}. A matrix with special structure can need fewer. A
\emph{preconditioner} is a transformation that makes the system easier. If $A$ can be
block-encoded together with a preconditioner, then the $\ka$ of the new system counts, and it can be
much smaller~\cite{Deiml2026}. We call a solver \emph{plain} if it block-encodes $A$ itself and
needs a number of queries at least proportional to $\ka$.

\paragraph{How expensive: the cost per query $C_{\mathrm{BE}}$.}
If the entries of $A$ follow a formula, as in many textbook problems, a query is cheap. If
they are stored numbers without a pattern, as in most real matrices, every query has to look
them up in a table. This needs many gates~\cite{Low2018}. We count the preparation of
$|b\rangle$ as a part of this cost.

\paragraph{How many repetitions: $R$.}
Task (1) needs one run. Task (2) needs about $1/\delta$ uses of the solver for a precision
$\delta$, with the help of amplitude estimation~\cite{Brassard2002}. Simple repeated
measurement would need about $1/\delta^2$ runs. In the worst case, task (3) needs a number of
runs that grows at least like $N/\log_2N$, because one run on about $\log_2N$ qubits can
deliver at most about $\log_2N$ bits of information~\cite{Holevo1973}.

\subsection{The constants are not yet settled}
The best algorithms reach the optimal growth
$Q=O(\ka\log(1/\eps))$~\cite{Costa2022}, but the constant in front differs a lot
between proofs and tests.
Proven bounds have leading constants of about 56~\cite{Dalzell2024} and
835~\cite{Jennings2025}. Tests on small random non-Hermitian matrices give much less, 3.4 to
5.6 at $\eps=10^{-2}$, if the length of $x$ is known~\cite{Costa2026}. Such a difference can decide who wins. For this reason we
do not depend on one value and use five models of the query count.

\paragraph{Key point.}
Three costs hide behind the famous $\log N$. The first is the condition number, seen through
the block encoding. The second is the price of loading data in every query. The third is the
number of runs needed to read the answer. The rest of this paper finds out how large they are.

\section{When can a quantum linear solver win? What theory decides}
\label{sec:theory}

Before measuring anything, we ask what can be \emph{proved}. A \emph{lower bound}
says that a cost cannot be smaller than a certain value. We combine lower bounds on the
factors of Eq.~\eqref{eq:factor}. The bound on reading the answer holds for every solver
whose output is read by measurements.
The bound on the queries holds only for plain solvers, and this difference will matter
later.

\begin{lemma}[Read-out]
\label{lem:readout}
Let a quantum linear solver prepare $|x\rangle=x/\|x\|$, $x\in\mathbb{C}^N$, on
$n=\lceil\log_2N\rceil$ qubits.
\begin{enumerate}[label=(\roman*),leftmargin=*,itemsep=1pt]
\item Any procedure that measures $m$ copies of $|x\rangle$ and computes from the
  outcomes alone an estimate $\tilde x$ with
  $\min_\theta\|\tilde x-e^{i\theta}|x\rangle\|_2<1/2$, with probability at least $2/3$ for
  every sign vector $x\in\{\pm1\}^N$, needs $m=\Omega(N/\log N)$.
\item With coherent access to the solver as a state-preparation unitary, and to its inverse, learning
  $|x\rangle$ to $\ell_2$ error $\delta$ needs $\tilde\Theta(N/\delta)$
  applications~\cite{vanApeldoorn2022}.
\item Let $M$ be Hermitian with $\|M\|_2\le1$ and given by a block encoding. Then $\langle
  x|M|x\rangle$ can be estimated to additive error $\delta$ with $O(1/\delta)$ uses of the
  solver and its inverse, by amplitude estimation~\cite{Brassard2002}.
\end{enumerate}
\end{lemma}

\noindent\emph{In simple words:} to learn the whole solution, the number of runs
must grow almost as fast as $N$, and the logarithmic advantage is gone. Item (i) follows from Holevo's
bound~\cite{Holevo1973}: $m$ copies of an $n$-qubit state carry at most $mn$ bits. But to
tell the possible solutions apart, we need a number of bits proportional to $N$.
Appendix~\ref{app:proofs} gives the proof with constants. The proof uses only the
number of qubits, so it also holds if each run gives $|x\rangle$ only approximately. The statement is about the worst
case. A solution which is known in advance to be simple can need far fewer copies.

\paragraph{Model problems.}
Many sparse systems come from second-order elliptic partial differential equations, such as
the Poisson equation for heat flow. Such an equation is placed on a regular grid in $d$ dimensions with $N$
unknowns. For such a family the number of nonzeros per row is constant,
$\ka=\Theta(\kappa)$, and $\kappa=\Theta(N^{2/d})$. The classical multigrid method computes
$x$ to any fixed accuracy in $\Theta(N)$ operations~\cite{Brandt1977}, which is optimal for
producing $x$. So multigrid is the right opponent.

\begin{theorem}[Dimension thresholds]
\label{thm:dims}
Consider such a family at fixed accuracy, with $T_{\mathrm q}$ as in Eq.~\eqref{eq:factor}.
Every run starts from $|0\cdots0\rangle$, the preparation of $|b\rangle$ is counted, and an
elementary gate acts on a bounded number of qubits. Part (a) holds for every quantum linear
solver; parts (b) and (c) are for plain solvers.
\begin{enumerate}[label=(\alph*),leftmargin=*,itemsep=1pt]
\item \emph{Full output.} Suppose that, for every right-hand side, the user needs $x$ to
  a relative accuracy better than $1/4$, with probability at least $2/3$, and obtains it
  only from measurements of the solver's output states. Then, in the worst case over right-hand sides,
  $T_{\mathrm q}=\Omega(N)$ gates, and no quantum linear solver used in this way is
  asymptotically faster than multigrid, in any dimension. For a plain solver the bound is
  stronger: $T_{\mathrm q}=\Omega(N^{1+2/d}/\log N)$.
\item \emph{State or scalar output, entries from a formula.} If $R=O(1)$,
  and a query and the preparation of $|b\rangle$ each cost $O(\mathrm{polylog}\,N)$ gates,
  then the best plain solver has
  $T_{\mathrm q}=\tilde\Theta(N^{2/d})$. For $d\le2$ there is no asymptotic speedup over
  multigrid; for $d\ge3$ a polynomial speedup of at most $\tilde O(N^{1-2/d})$ is possible.
\item \emph{Entries from a table.} Let the equation have a freely varying coefficient, so
  that the $L=\Theta(N)$ matrix entries of $w$ bits form at least $2^{\beta wL}$ different
  tables, with a constant $0<\beta\le1$. Suppose the solver accesses the entries only through
  one fixed unitary lookup circuit, applied at least once per query. The circuit is built from
  Clifford$+T$ gates, the usual gate set of error-corrected computers. It has
  $q\le c\sqrt{wL}$ qubits with $c<\sqrt{\beta/2}$, and no intermediate measurements. Then,
  for all but a vanishing fraction of these tables, each query needs $\Omega(\sqrt{wN})$ $T$
  gates, $T_{\mathrm q}=\Omega(N^{2/d+1/2})$, and a speedup over multigrid requires $d>4$.
\end{enumerate}
\end{theorem}

\noindent\emph{Proof.} (a)~Every $x$ arises from the right-hand side $b=Ax$, and a
relative error below $1/4$ in $x$ gives an error below $1/2$ in $x/\|x\|$.
Lemma~\ref{lem:readout}(i) then gives $R=\Omega(N/\log N)$ for some right-hand side whose
solution is a sign vector, and each copy costs one run. In such a state each of the
$n-1$ less significant output qubits is found in $|1\rangle$ with probability at least $1/3$.
A small error of the solver changes this only a little. A qubit that no gate has touched is
still in $|0\rangle$, so every run needs $\Omega(\log N)$ gates, and the product is
$\Omega(N)$. If the solver is also run backward, Lemma~\ref{lem:readout}(ii) takes the place
of (i), and the bound stays the same up to logarithmic factors. A plain solver needs
$Q=\Omega(\ka)=\Omega(N^{2/d})$ queries per run, which gives the stronger bound. Parts (b)
and (c) use the same $Q$. (b)~The lower bound follows from $C_{\mathrm{BE}},R\ge1$, and the
matching upper bound from the optimal solver~\cite{Costa2022} with a formula-based query.
(c)~One lookup circuit can implement only one table, and a counting argument for
Clifford$+T$ circuits~\cite{Low2018} shows that circuits with few $T$ gates cover only a
vanishing fraction of the $2^{\beta wL}$ tables of the family; Appendix~\ref{app:proofs}
gives the details. Comparing $T_{\mathrm q}$ with the $\Theta(N)$ cost of multigrid gives each claim.
$\square$

\noindent An example for part (c) is heat flow through a material that changes from point
to point. Every face between two grid cells has its own conductivity. It is stored with $w$
bits and lies between two fixed positive bounds. Such bounds keep $\kappa=\Theta(N^{2/d})$, and
$\beta$ is about $d/(2d+1)$. We assume that multigrid keeps its $\Theta(N)$ cost for these
bounded coefficients.

\medskip
\noindent\emph{In simple words:} (a)~If you want the whole solution, the quantum computer cannot
overtake multigrid on these problems. In the worst case, just reading the answer already takes as
long as solving the system classically. (b)~If one number is enough and the matrix follows a formula, a plain
quantum solver can win for large problems. But this needs three or more dimensions.
(c)~If the matrix is stored data, looking up its entries costs a lot. With limited
quantum memory, a plain solver would then need at least five dimensions, but physical space has
only three.

\paragraph{What a preconditioner changes.}
Parts (b) and (c) depend on a query count that grows with $\ka$. A quantum solver that uses
the structure of the equation can avoid this growth. Deiml and Peterseim~\cite{Deiml2026}
block-encode the finite-element matrix \emph{together} with a multilevel (BPX)
preconditioner. The new condition number does not grow with $N$. For output numbers they obtain
an advantage already in two dimensions, without assuming a smooth solution. Bagherimehrab et
al.~\cite{Bagherimehrab2026} reach a similar goal for periodic problems with a wavelet
preconditioner. Such solvers are outside parts (b) and (c), but part (a) still applies to
them. So far they are worked out for regular grids and for entries that
a circuit can compute. We are not aware of a
comparable construction for a general stored matrix. Section~\ref{sec:scaling} estimates
where the preconditioned solver would overtake multigrid.

\paragraph{What is new here.}
The idea of comparing growth exponents is not ours. Baglio~\cite{Baglio2026} adds the
exponents for reading the answer, for the condition number and for the gates of one query, and
compares the sum with the classical exponent. He also uses the bound of Low et
al.~\cite{Low2018}, that loading $N$ stored numbers needs about $\sqrt N$ costly gates. Parts
(a) and (b) follow from known bounds in the same way, and the threshold $d>4$ of part (c)
agrees with his test. What we add in part (c) is the proof for this family. The matrices of an
elliptic problem are only a small part of all possible tables, so a bound for arbitrary data
does not cover them by itself. We count inside the family and state the needed limit on the
quantum memory.

\paragraph{Key point.}
If the full solution is needed, no quantum solver overtakes multigrid on these problems in the
worst case. If a few numbers are
enough, a plain quantum solver needs at least three dimensions, or more than four if its data
come from a table. At fixed accuracy, and with entries from a
formula, a preconditioned one is free from these two limits. But theory does not say \emph{from what size}. For this we need the constants, and we turn to measurement.

\section{Methods: how the two costs are obtained}
\label{sec:methods}

The classical cost is \emph{measured}. The quantum cost is \emph{modelled}, because no quantum
computer today can run these problems. The errors of present machines are too large for circuits
of this length. Take our matrix \texttt{bfw62b}, which has only 62 unknowns. We estimate that one solution needs about three million Toffoli gates on error-free qubits. So we calculate the
quantum cost from published formulas, we keep the model generous, and we test it with small
simulated circuits (Section~\ref{sec:res-circuits}).

\subsection{The matrices: a complete collection}
\label{sec:data}
We start from all 498 matrices that the Matrix Market~\cite{Boisvert1997} listed by name in
December 2026. They come from fluid flow, structural analysis, chemical engineering, power
networks, oceanography, particle physics and other fields. Table~\ref{tab:funnel} shows every
exclusion with its reason. No matrix was removed because of its result.

\begin{table}[htbp]
\centering
\caption{From the complete collection to the study set. The rules are applied in this order.}
\label{tab:funnel}
\small
\begin{tabular}{lrr}
\toprule
Rule & Removed & Left \\
\midrule
All matrices listed by Matrix Market & -- & 498 \\
No file in Matrix Market format offered & 10 & 488 \\
Not square & 16 & 472 \\
File gives only the positions of the entries, no values & 97 & 375 \\
Same matrix as another one & 3 & 372 \\
Diagonal (solved by $N$ divisions) & 18 & 354 \\
Numerically singular, $\sigma_{\min}\le N\eps_{\mathrm{mach}}\sigma_{\max}$ & 60 & \textbf{294} \\
\bottomrule
\end{tabular}
\end{table}

The \textbf{294 matrices} have $N=27$ to 49\,152 unknowns, a median of 1052, and belong to 51
sets of the collection. Of these, 220 are nonsymmetric, 52 positive definite, 5 negative
definite and 17 symmetric indefinite; 20 are complex. Their condition numbers
$\kappa=\sigma_{\max}/\sigma_{\min}$ range from 3.7 to $2.2\times10^{13}$. For $N\le5000$
(255 matrices) we compute $\kappa$ from a full dense decomposition, and for larger matrices
with the Lanczos method. On the 255 smaller matrices the two ways agree within 0.03\%.

\paragraph{The QCD matrices.}
Fourteen files come from quantum chromodynamics (QCD), the theory of the strong nuclear
force. They contain a matrix $D$, while the system to be solved is $A=I-kD$ with
$0\le k<k_c$, where the collection lists the critical value $k_c$ of each file. We use
$k=0.99\,k_c$ and test $0.9\,k_c$ and $0.999\,k_c$ as well. Counted in gates, the quantum
solver wins on all of these matrices, so we give the main result with and without them.

\subsection{The classical cost: measured}
\label{sec:ccost}
For each matrix we draw a random solution $x_{\mathrm{true}}$ and set
$b=Ax_{\mathrm{true}}$. Every solver must reach a \emph{true} relative error
$\|x-x_{\mathrm{true}}\|/\|x_{\mathrm{true}}\|\le\eps=10^{-2}$. This is at least
as strict as what we ask from the quantum side. We do not stop on the residual, since a small residual can hide a large error when $\kappa$
is large. A real user does not know $x_{\mathrm{true}}$ and would need some more iterations to be
sure. So this rule helps the iterative solvers. Direct solvers do not need it. Also, the right-hand side is $b = A x_{\mathrm{true}}$, where $x_{\mathrm{true}}$ has independent standard normal entries (complex for complex matrices), drawn with a seed fixed by the matrix name. Solvers stop when the true relative error $\|x - x_{\mathrm{true}}\|/\|x_{\mathrm{true}}\|$ falls below $\eps$.
\vspace{1mm}

Up to 13 standard solvers~\cite{Saad2003} are tried on each matrix: sparse LU
factorisation~\cite{Li2005} with two orderings; the symmetric factorisation $LDL^T$ for
definite matrices; the iterative methods CG, MINRES, GMRES, CGNR and BiCGSTAB, as the class
of the matrix permits; and iterative methods with Jacobi, incomplete-LU (three drop
tolerances) and algebraic multigrid~\cite{Bell2022} preconditioners. We count the
floating-point operations (flops) of each run, setup included. For two setups the libraries do
not report the work. For the incomplete LU we give a low and a high count. For algebraic
multigrid we use our own estimate; it is the cheapest solver on only four matrices. A solver is
stopped when it has cost more than the cheapest one so far, or after 120 seconds. No iterative
solver reached its time or iteration limit while it was still cheaper than the best one. On
three matrices, LU with the second ordering did not finish in time.

The smallest count over all solvers is the classical cost $C_{\mathrm{best}}$. Because of the
incomplete LU, some numbers of quantum wins are given as a range. The first number counts
\emph{certain} wins (cheaper than the low classical count). The second also includes
\emph{possible} wins (cheaper than the high count). ``Best'' always means the best among the
solvers that we tried. Adding one more solver could only reduce the number of quantum wins.

\subsection{The quantum cost: modelled}
\label{sec:qcost}
Our main model is a solver based on the quantum singular value transformation
(QSVT)~\cite{Gilyen2019} with all constants set to one,
\begin{equation}
T_{\mathrm{QSVT}}=\underbrace{\ka\log_2(\ka/\eps)}_{Q}\cdot
\underbrace{\log_2N}_{C_{\mathrm{BE}}},\qquad R=1 .
\label{eq:tqsvt}
\end{equation}
Here $R=1$ means that we take every run to be successful; Section~\ref{sec:res-circuits} tests
this. For the normalisation $\alpha$ in Eq.~\eqref{eq:ka} the quantum side receives the better of
two standard encodings~\cite{Gilyen2019}: sparse access,
$\alpha=\sqrt{s_rs_c}\,\max_{ij}|a_{ij}|$ with at most $s_r$ nonzeros per row and $s_c$ per
column, or a quantum data structure, $\alpha=\|A\|_F$. The second one
needs a large quantum memory (QRAM), which does not exist today. It is the better one on 196 of
the 294 matrices. With sparse access alone, the wins at $\Cq=1$ would be 43--47 instead of
46--51. For HHL we use its stated
cost~\cite{Harrow2009}, $s^2\kappa^2\log_2N/\eps$ with $s=\max(s_r,s_c)$, also with constants
one.

Equation~\eqref{eq:tqsvt} counts quantum gates, while $C_{\mathrm{best}}$ counts flops. We
connect them by an \emph{overhead factor} $\Cq$, the number of flops that one quantum gate is
worth. Baglio~\cite{Baglio2026} uses the same idea and calls it the price of a gate. The quantum solver \emph{wins} on a matrix if
\begin{equation}
\Cq\,T_{\mathrm{QSVT}}<C_{\mathrm{best}} .
\label{eq:win}
\end{equation}
The value $\Cq=1$ is very friendly to the quantum side. We report $\Cq=1,10,10^2,10^3,10^4$.

\subsection{Five models of the query count}
\label{sec:qmodels}
Since the constants are not settled, we repeat the main results under five models. All aim
at a trace distance of at most $\eps$ between the output state and $|x\rangle$.
Appendix~\ref{app:qmodels} gives their exact sources.
\begin{enumerate}[label=(\roman*),leftmargin=*,itemsep=1pt]
\item \emph{Idealised} (main model): $Q=\ka\log_2(\ka/\eps)$.
\item \emph{Tightest proven bound}, from the shortcut solver of Dalzell~\cite{Dalzell2024};
  its leading term is $56\,\ka$, or less for small $\ka$.
\item \emph{Proven bound of Jennings et al.}~\cite{Jennings2025} for a randomised adiabatic
  solver, with leading term $835\,\ka$.
\item \emph{Known-norm model}: $Q=\ka\ln(2\sqrt2/\eps)=5.64\,\ka$, the leading term of the
  shortcut solver if $\|x\|$ were known in advance~\cite{Dalzell2024}. This is
  optimistic, because $\|x\|$ is usually not known.
\item \emph{Optimal-scaling model}: $Q=\kappa\sqrt s\ln(1/\eps)$, the optimal growth for
  entry-by-entry access~\cite{BravoPrieto2026} with every constant set to one. No
  algorithm with known constants reaches it.
\end{enumerate}
On our matrices, models (ii) to (v) ask for a median of 2.0, 29, 0.19 and 0.15 times the
idealised count.

\subsection{From gates to seconds}
\label{sec:time-methods}
\emph{Quantum time} is $Q\cdot C_{\mathrm{query}}\cdot\tau$. Here $C_{\mathrm{query}}$ is the
number of Toffoli gates of one query when the entries are stored numbers. It covers a lookup of
a row index, of a column index and of two 20-bit values, and one preparation of $|b\rangle$. Both encodings are charged the same price, and arithmetic is
not counted. Each lookup uses a select--swap circuit~\cite{Low2018} of the best block size.
The time per Toffoli gate on an error-corrected computer is taken as $\tau=1$, 10 or
$100\,\mu$s; the middle value follows from the estimate of Gidney and
Eker{\aa}~\cite{Gidney2021}, about $2.7\times10^9$ Toffoli gates in 7.4 hours, repetitions included. We let the
gates run one after another. A computer that runs several of them at once corresponds to a
smaller $\tau$. Five query
models and three gate times give 15 \emph{scenarios}. As an extreme limit we also ask what
would happen if looking up an entry cost nothing, so that a query needs only $\log_2N$ gates.

\emph{Classical time} is measured on one core of a desktop computer (AMD Ryzen~5 8600G,
Python~3.12, SciPy~1.18). For each matrix we time the three solvers with the smallest flop count
and the direct solvers, except those that were already far slower in the flop count runs. Each
time is the median of at least five runs and includes every setup step. The fastest solver
counts.

\subsection{Families and prediction}
\label{sec:stats-methods}
Many matrices of a collection are close relatives, for example the same flow problem at several
speeds. Relatives are not independent evidence. We therefore group the matrices into 50
\emph{families}: the sets of Matrix Market, joined if they share a sparsity pattern or are
two versions of one problem. Confidence intervals come from a bootstrap that redraws whole
families. We also ask whether a win can be predicted. We fit a linear (ridge)
regression of the cost margin $\log_{10}(T_{\mathrm{QSVT}}/C_{\mathrm{best}})$ on simple
features such as $N$ and $\kappa$. We test it only on families that it has never seen.

\subsection{Growing Poisson problems}
\label{sec:scaling-methods}
Real matrices have a fixed size. To see what happens when a problem grows, we solve the
Poisson equation $-\Delta u=1$ with $u=0$ on the boundary, in one, two and three dimensions,
on grids with up to two million unknowns. The entries follow a formula, so that nothing has
to be looked up; this is the best case for a quantum computer. The classical side uses the
fastest of full multigrid, the fast sine transform, $LDL^T$ and CG. Beyond the largest
measured size, its time is taken as proportional to $N$. The quantum side uses two solvers:
\begin{itemize}[leftmargin=*,itemsep=1pt]
\item the \emph{plain} solver, with $\ka=1/\sin^2(\pi h/2)$ for the grid spacing $h$;
\item the \emph{preconditioned} solver of Deiml and Peterseim~\cite{Deiml2026}, for which we
  compute the smallest singular value $\sigma_{\min}$ of the encoded matrix numerically. With
  their normalisation, $\ka=\sqrt{4d\ell}/\sigma_{\min}$ on a grid with $\ell$ levels, that is,
  $h=2^{-\ell}$. Beyond the largest grid that we computed, we keep $\sigma_{\min}$ at its last
  value; between the last two grids it changes by only about 0.1\%. Their method solves two systems and returns numbers computed from $u$, not the
  state itself.
\end{itemize}
Both use the idealised query count. A query is charged with $4\log_2N+40$ Toffoli gates for
the plain solver and $4d\ell+d\ell\log_2\ell+40$ for the preconditioned one. The second formula is our
own rough estimate. The task is to find one number, the mean of $u$, to a relative precision
of 1\%. We use amplitude estimation with constant one, so $R$ is the number of
uses of the solver. It is computed from the actual size of the signal and lies between 114 and
269.

\subsection{Fairness of the Comparison}
\label{sec:fair}
We do not try to be neutral. Table~\ref{tab:fair} shows that nearly every open choice is
decided in favour of the quantum side. A quantum loss under such conditions is therefore
strong evidence, while a quantum win only says that an advantage is not excluded.

\begin{table}[htbp]
\centering
\caption{What each side receives in the comparison on real matrices.}
\label{tab:fair}
\footnotesize
\setlength{\tabcolsep}{4pt}
\newcolumntype{L}[1]{>{\raggedright\arraybackslash}p{#1}}
\begin{tabular}{L{0.27\linewidth}L{0.33\linewidth}L{0.30\linewidth}}
\toprule
Item & Quantum side & Classical side \\
\midrule
Hardware & error-free logical qubits & one core of a desktop computer \\
Algorithm cost & near-optimal query count, constants one & measured work and time \\
Access to $A$ & better of two encodings, one of them with QRAM & reads the matrix \\
Output & quantum state only & full vector $x$ \\
Loading and read-out & free when counting gates; only loading is charged in seconds & -- \\
Value of $\ka$ & given for free & not needed \\
Success and stopping & every run succeeds & iterative solvers stop as soon as the true error is small enough \\
\bottomrule
\end{tabular}
\end{table}
\noindent \textit{The use of an AI tool in this work is described in the Declarations.}
\section{Results}
\label{sec:results}

The results are organized around several key questions that naturally arise when evaluating quantum linear system solvers: whether the choice of comparison metric affects the outcome, how frequently the quantum solver outperforms classical methods and on which matrix classes, what overhead is incurred to read out the solution, how reliable the underlying quantum model is, how the solver behaves in real time, and how its performance scales as the problem size grows.

\subsection{The way of comparing decides the answer}
\label{sec:cascade}

\begin{figure}[t]
\centering
\includegraphics[width=0.95\linewidth]{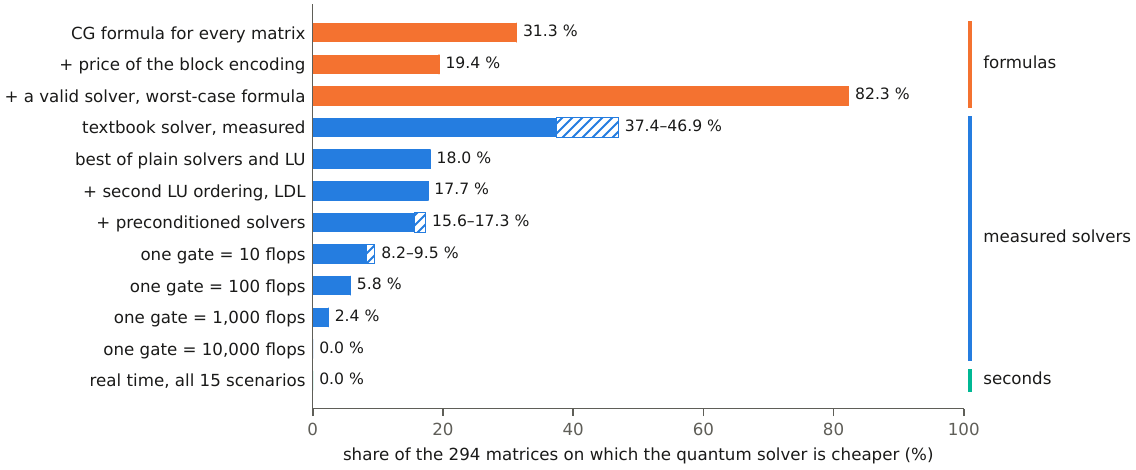}
\caption{One set of 294 matrices, twelve ways of comparing. Each bar is the share of matrices
on which the quantum solver is cheaper ($\eps=10^{-2}$). The quantum cost is that
of the idealised model, and one gate counts as one flop unless the label says otherwise. Orange: textbook formulas for the
classical side. Blue: measured classical solvers, first with more and more solvers included,
then with a rising price of a quantum gate. Last row: estimated quantum seconds against
measured classical seconds. Hatched parts are possible wins.}
\label{fig:cascade}
\end{figure}

Figure~\ref{fig:cascade} keeps the matrices fixed and changes only the way of comparing. If
the classical cost is taken from the textbook formula of the CG method for every matrix, the
quantum solver appears to win on 31.3\% of them. If the quantum side also pays for its block
encoding, the share falls to 19.4\%. If each matrix is given a solver that is valid for it,
again with its worst-case formula, the share jumps to 82.3\%. All three use formulas that
one finds in textbooks~\cite{Saad2003}, yet they do not agree even roughly. The formulas are
$\mathrm{nnz}\sqrt\kappa\ln(2/\eps)$ flops for CG, $2\,\mathrm{nnz}\,\kappa\ln(2/\eps)$ for
symmetric indefinite matrices and $4\,\mathrm{nnz}\,\kappa\ln(2/\eps)$ for nonsymmetric ones.
In the first comparison the quantum solver is charged with $\kappa$, in the other two with
$\ka$.

Measurement removes this confusion, but only if it is done carefully. With the one textbook
solver of each matrix class, the quantum side still wins on 37.4--46.9\%. This solver is a
weak opponent: at the median it costs at least about 250 times more than the cheapest solver
on the same matrix. On 35 matrices it did not finish within our limits. When we allow all plain iterative methods and sparse LU, the share drops to
18.0\%, and with all solvers it settles at \textbf{15.6--17.3\%}. The cheapest solver is a
direct method (LU or $LDL^T$) on 184 matrices, a preconditioned iterative method on 93 and a
plain iterative method on 17.

\emph{The lesson is simple.} A quantum advantage is as large as the classical opponent is
weak. Any claim should therefore say which classical solvers were really run.

\subsection{Counting gates: a small group of winners}
\label{sec:main}

\begin{table}[htbp]
\centering
\caption{Number of matrices on which the quantum solver is cheaper than the best measured
classical solver, when one quantum gate is worth $\Cq$ flops. Task: quantum state only.
A range gives certain and possible wins.}
\label{tab:main}
\small
\begin{tabular}{lccccc}
\toprule
Query model & $\Cq=1$ & 10 & $10^2$ & $10^3$ & $10^4$ \\
\midrule
\multicolumn{6}{l}{\emph{All 294 matrices}} \\
(i) Idealised (main) & \textbf{46--51} & 24--28 & 17 & 7 & 0 \\
(ii) Tightest proven bound & 37--41 & 18--19 & 10 & 2 & 0 \\
(iii) Proven bound, Jennings et al. & 17--19 & 9 & 0 & 0 & 0 \\
(iv) Known-norm model & 57--64 & 32--39 & 18--19 & 9 & 1 \\
(v) Optimal-scaling model & 60--65 & 43--45 & 20--22 & 14 & 8 \\
HHL~\cite{Harrow2009}, constants one & 0 & 0 & 0 & 0 & 0 \\
\midrule
\multicolumn{6}{l}{\emph{Without the 14 QCD matrices (280 matrices)}} \\
(i) Idealised (main) & \textbf{32--37} & 10--14 & 3 & 0 & 0 \\
\bottomrule
\end{tabular}
\end{table}

Table~\ref{tab:main} gives the main count. If a quantum gate were as cheap as a flop, the
quantum solver would win on 46--51 of the 294 matrices. If a gate is worth 100 flops, 17
matrices (5.8\%) remain, and at $10^4$ flops none. The original HHL algorithm never wins. The
choice of the query model matters: at $\Cq=1$ the certain wins vary from 17 to 60.

\paragraph{Relatives count less.}
The 294 matrices contain many relatives. If whole families are redrawn, the 95\% interval of
the rate of certain wins is 5.9--30.5\%. A formula that treats every matrix as independent would give
11.9--20.2\%, which is far too narrow. In terms of information, our 294 matrices are worth
only about 33 independent ones. The wins come from 13 of the 50 families.

\paragraph{The special role of QCD.}
The quantum solver wins on all 14 QCD matrices, and most of its large wins are among them.
Without them the rate is 11.4--13.2\% (95\% interval of the certain wins 4.5--22.7\%), and at
$\Cq=100$ only three wins remain. We therefore examined this group closely. The wins stay for
all three values of $k$ up to $\Cq=100$. They also stay when each side may use the even-odd
reduction, a common first step in QCD that removes half of the unknowns. It roughly halves the
classical cost. On the seven smaller matrices it nearly halves the quantum cost as well. On the
seven larger ones it would more than double the quantum cost, so there the quantum solver keeps
the original matrix. At $\Cq=1$ there is even a simple reason why no better
iterative method can change the result. If the quantum solver takes the better of the two systems, its modelled cost is less
than the cost of
\emph{one} product of $A$ with a vector, and every iterative method needs at least one. For $\Cq\ge10$ this argument no longer covers all cases, and a multigrid method made for
QCD, which we did not run, may win some of them back.

\subsection{Which matrices win? Look at the condition number}
\label{sec:predict}

\begin{figure}[t]
\centering
\includegraphics[width=0.8\linewidth]{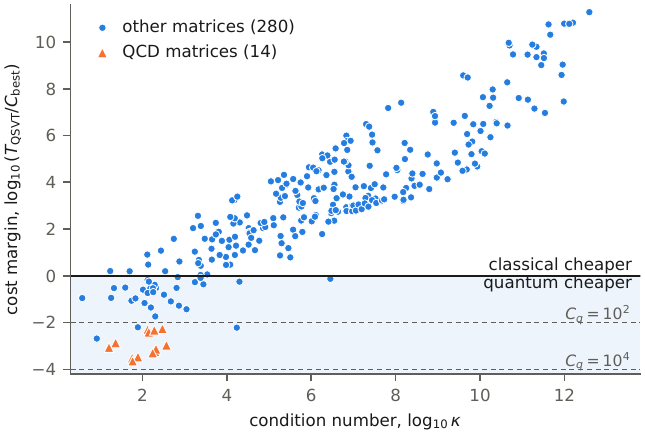}
\caption{Cost margin against condition number for all 294 matrices (idealised model, low
classical count). Below zero (shaded) the
quantum solver is cheaper at $\Cq=1$. The dashed lines show where this border moves if a
quantum gate is worth $10^2$ or $10^4$ flops.}
\label{fig:margin}
\end{figure}

Figure~\ref{fig:margin} shows that the wins are not spread by chance. Of the 47 matrices with
$\kappa<1000$, 39 are certain quantum wins. Of the other 247, only 7 are. The median
condition number of these 46 matrices is 167. For the 243 clear losses it is about
$6.8\times10^6$. For most real matrices in the collection, the condition number is simply too large: the
median $\kappa$ of all 294 is $1.8\times10^6$.

This also makes the result easy to predict. We measure the quality of the prediction by the
area under the ROC curve (AUC), where 0.5 is guessing and 1 is perfect. On families that the
model has never seen, the condition number alone reaches an AUC of 0.97. Together with the size $N$ it reaches 0.99, and
the cost margin is then predicted within a typical factor of 4. Further features, such as
bandwidth or matrix class, do not improve the separation; they only bring the typical factor
down to about 3. But we must be careful here. The
quantum cost is itself a formula of $\ka$ and $N$, so a part of this agreement is built in.
What the model really learns from data is the classical cost. We also give it the true $\kappa$,
which a user usually does not know in advance.

\subsection{Reading the answer removes most wins}
\label{sec:output}

\begin{table}[htbp]
\centering
\caption{Quantum wins (of 294, idealised model) by what the user needs from the solution.}
\label{tab:output}
\small
\begin{tabular}{lccc}
\toprule
Output required & $\Cq=1$ & 10 & $10^2$ \\
\midrule
(1) Quantum state only & 46--51 & 24--28 & 17 \\
(2) One number $\langle x|M|x\rangle$ to $\pm10^{-2}$, $\|M\|_2\le1$ (100 uses) & 17 & 7 & 0 \\
(3) Full vector ($N/\log_2N$ runs) & 6 & 0 & 0 \\
\bottomrule
\end{tabular}
\end{table}

So far the quantum solver had to deliver only a state, while the classical solver delivers
every entry of $x$. Table~\ref{tab:output} asks for a usable answer. The constants in the number of runs are set to one. For one
number, 17 wins remain at $\Cq=1$, and 14 of them are the QCD matrices. For the full vector, 6
remain at $\Cq=1$ and none at $\Cq=10$. This agrees
with Lemma~\ref{lem:readout}: the more we want to know, the less is left of the advantage.

\subsection{Counting the robustness}
\label{sec:robust}

\begin{table}[htbp]
\centering
\caption{Quantum wins (of 294, idealised model) when one part of the setting is changed.}
\label{tab:robust}
\small
\begin{tabular}{lccccc}
\toprule
Setting & $C_q=1$ & 10 & $10^2$ & $10^3$ & $10^4$ \\
\midrule
Main: random $x$, $\varepsilon=10^{-2}$ & 46--51 & 24--28 & 17 & 7 & 0 \\
Another random $x$ & 46--51 & 24--28 & 16 & 7 & 0 \\
All entries of $x$ equal to 1 & 41--45 & 21--23 & 16 & 7 & 0 \\
All entries of $b$ equal to 1 & 45--49 & 22--24 & 16 & 8 & 2 \\
Lower accuracy, $\varepsilon=10^{-1}$ & 45--48 & 22--24 & 11--12 & 0 & 0 \\
Higher accuracy, $\varepsilon=10^{-3}$ & 45--49 & 23--28 & 17 & 9 & 0 \\
\bottomrule
\end{tabular}

\end{table}

A result is useful only if it does not depend on one lucky choice. Table~\ref{tab:robust}
changes the right-hand side and the accuracy, one at a time, and measures the iterative
solvers again. At $\Cq=1$ the certain wins stay between 41 and 46, and no setting gives more of
them than the main one. For a larger $\Cq$ there are small movements in both directions: with
$b=\mathbf1$, for example, two matrices win even at $\Cq=10^4$. The lower
accuracy $\eps=10^{-1}$ makes the largest difference: 11--12 wins remain at $\Cq=100$ instead of
17, and none at $\Cq=10^3$ instead of 7. The general picture does not
change.

\subsection{Can the quantum model be trusted? A test with circuits}
\label{sec:res-circuits}

\begin{table}[htbp]
\centering
\caption{Simulated QSVT circuits. $Q_1$: queries in one run. $p$: probability that a run
succeeds. Total: expected queries with amplitude amplification, if $p$ is known. Last column: total divided
by the idealised count of Eq.~\eqref{eq:tqsvt}.}
\label{tab:circuits}
\small
\begin{tabular}{lrrrrrr}
\toprule
System & $N$ & $\ka$ & $Q_1$ & $p$ & Total & Ratio \\
\midrule
\texttt{bfw62b} & 62 & 53.0 & 483 & 0.019 & 4850 & 7.4 \\
\texttt{dwb512} & 512 & 28.9 & 263 & 0.12 & 1021 & 3.1 \\
\texttt{rdb968} & 968 & 13.8 & 125 & 0.066 & 675 & 4.7 \\
\midrule
1D Poisson, plain & 3 & 6.8 & 61 & 0.87 & 70 & 1.1 \\
 & 7 & 26.3 & 239 & 0.81 & 296 & 1.0 \\
 & 15 & 104 & 951 & 0.77 & 1237 & 0.9 \\
\midrule
1D Poisson, preconditioned & 3 & 2.0 & 17 & 0.82 & 21 & 1.4 \\
 & 7 & 2.4 & 21 & 0.80 & 26 & 1.4 \\
 & 15 & 2.8 & 25 & 0.79 & 32 & 1.4 \\
\bottomrule
\end{tabular}
\end{table}

All quantum costs above come from formulas. To see whether the main formula is reasonable, we
built complete QSVT circuits for nine small systems and simulated them exactly
(Table~\ref{tab:circuits}). Three are real matrices of the benchmark, chosen because
they are small and have a small $\ka$. The polynomial is the
one of lowest possible degree for the required accuracy, found by linear programming, and
the block encoding enters as an exact unitary matrix. Every circuit reached
the required accuracy: the trace distance was at most 0.0038, and 0.01 was allowed.

One run needs about $9\,\ka$ queries, close to the idealised count or below it. But a run
does not always succeed. On the three real matrices the success probability is only 2\% to
12\%, and after amplitude amplification the circuits need \textbf{3.1 to 7.4 times} the
idealised count. If this factor of 7.4 applied to all matrices, the wins at $\Cq=1$ would
fall from 46--51 to 27--30. This is the cost of a simple QSVT solver. The solver behind model
(ii) avoids a part of it: for \texttt{bfw62b} it is proven to need at most about 1800 queries
on average, against 4850 here and 655 in the idealised count. In both cases our main model is friendly to
the quantum side. On the
Poisson systems, where the right-hand side is smooth, the formula agrees within about 40\%. The test
also shows the power of preconditioning: for $N=15$ it reduces the queries of one solve from
1237 to 32.
The systems are of course tiny, and the gates inside a query are not simulated.

\subsection{Counting seconds: no winner}
\label{sec:wallclock}

\begin{figure}[t]
\centering
\includegraphics[width=0.8\linewidth]{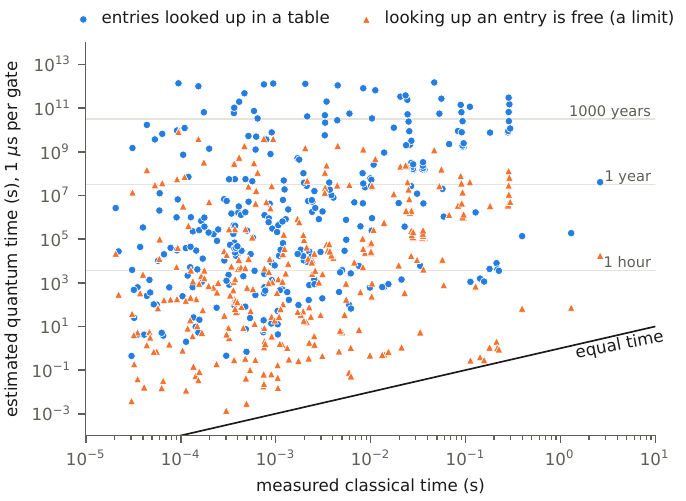}
\caption{Estimated quantum time against measured classical time for all 294 matrices, with the
idealised query count and $1\,\mu$s per gate. Failed runs and reading the answer are not
charged. Blue: matrix entries are looked up in a table.
Orange: a limit in which looking up an entry is free. All points lie above the line of equal
time.}
\label{fig:wallclock}
\end{figure}

Counting gates assumed that a query costs only $\log_2N$ gates, about 10 at the median. For a matrix of stored
numbers this is far from true: one query needs a median of 4029 Toffoli gates, and up to
61,076. If this is charged and the result is converted to time, the quantum solver is slower
on \textbf{all 294 matrices in all 15 scenarios} (Fig.~\ref{fig:wallclock}). The closest case
is the matrix \texttt{dwb512}. With the idealised count at $1\,\mu$s per gate, the quantum
solver needs 1392 times longer. Under the most optimistic query model it still needs 204
times longer. To close even this smallest gap, one Toffoli gate would have to take about 5\,ns
instead of $1\,\mu$s. At the median over all matrices, with the idealised count, the factor is
about $10^9$.

The 46 matrices that win in gates show the difference well. A classical computer solves them
in a median of 2.0 milliseconds. The quantum computer would need a median of 131 seconds, even
at $1\,\mu$s per gate. The QCD matrices, which are the clearest wins in gates, take less than
0.23 seconds classically, against one minute to more than two hours on the quantum side. The
wins in gates and the losses in seconds are not a contradiction. The first count leaves out
the loading of data, and the second shows what it costs.

If the data loading were free, then with the idealised count, the best matrix then comes within a
factor of 1.9, but there is still no win, and the two proven bounds give none either. Only the
two optimistic models, (iv) and (v), give 3 and 9 wins, and only at
$1\,\mu$s per gate. All of them are QCD matrices except \texttt{dwb512}. We know of no circuit that
looks up stored entries at such a price. A quantum memory (QRAM) is meant to do this, but none of
useful size exists. So under our assumptions, for stored matrices with up to about 50,000
unknowns, classical solvers are too fast to be overtaken.

\subsection{Growing problems: a narrow route opens}
\label{sec:scaling}

\begin{figure}[t]
\centering
\includegraphics[width=0.95\linewidth]{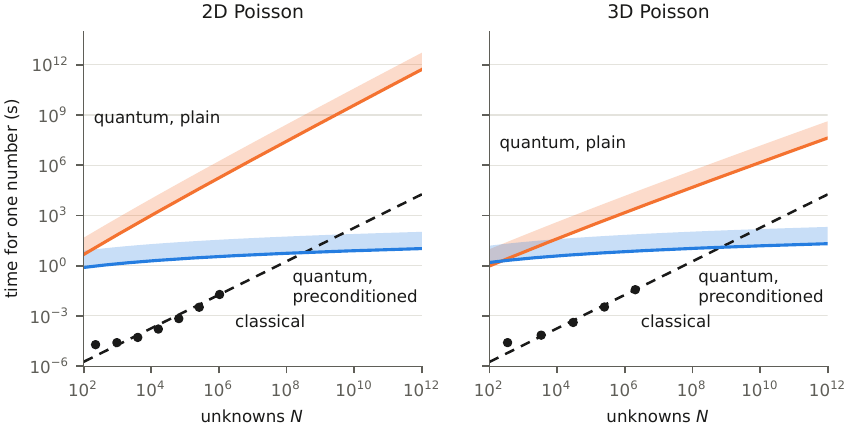}
\caption{Time to find one number, the mean of the solution, to 1\% for growing Poisson
problems in two and three dimensions; Table~\ref{tab:scaling} also has one dimension. Dots: measured classical time of the fastest solver, which is the fast sine transform at every
size; dashed: its extension. Coloured lines: quantum
estimate with the idealised query count at $1\,\mu$s per Toffoli gate; the band reaches up to $10\,\mu$s. The plain quantum
solver stays above the classical line over the whole range shown. The preconditioned one
crosses it.}
\label{fig:scaling}
\end{figure}

\begin{table}[htbp]
\centering
\caption{Projected size $N^\ast$ from which the quantum solver finds the mean of the Poisson
solution faster than the classical one, for a fixed accuracy of 1\% and the idealised query
count. In brackets: classical time at $N^\ast$ on one core.}
\label{tab:scaling}
\small
\begin{tabular}{llcc}
\toprule
Solver & Dimension & $1\,\mu$s per Toffoli & $10\,\mu$s per Toffoli \\
\midrule
Plain & 1D, 2D & never & never \\
 & 3D & $4.6\times10^{23}$ & $9.1\times10^{26}$ \\
\midrule
Preconditioned & 1D & $6.5\times10^{7}$ (4 s) & $7.9\times10^{8}$ (51 s) \\
 & 2D & $3.5\times10^{8}$ (6 s) & $4.3\times10^{9}$ (79 s) \\
 & 3D & $7.1\times10^{8}$ (13 s) & $8.6\times10^{9}$ (155 s) \\
\bottomrule
\end{tabular}
\end{table}

If classical computers are too fast for small problems, we should look at large ones.
Figure~\ref{fig:scaling} and Table~\ref{tab:scaling} do this for the Poisson equation, where
all entries follow a formula.

For the \emph{plain} quantum solver the estimate agrees with the theory of
Section~\ref{sec:theory}. In
one and two dimensions it never overtakes the classical solver. In three dimensions it does so
in principle, but only beyond $10^{23}$ unknowns. At this size, both sides would need more than
200 million years.

The \emph{preconditioned} solver behaves differently. On the largest 2D grid for which we
computed it (261,121 unknowns), its condition number $\ka$ is 6.0, while the plain solver
sees about 106,000. As a result the quantum time grows only slowly with $N$ (by a factor of 2.3 in
three dimensions, from 3375 to two million unknowns), and crossovers
appear between $6.5\times10^7$ and $8.6\times10^9$ unknowns. The classical solution of such
problems takes between a few seconds and a few minutes on one core. This is a size that people
do solve. 

A crossover appears here even in one and two dimensions. The reason is that we keep the accuracy
fixed at 1\% while the grid grows. The picture changes if the accuracy must improve together
with the grid. For smooth solutions and linear finite elements, even an ideal preconditioner then gives an advantage only
in three or more dimensions~\cite{Montanaro2016}. Baglio~\cite{Baglio2026} finds the
same. He places the three-dimensional crossover between $7\times10^5$ and $3\times10^9$ unknowns
if one gate costs as much as one classical operation, and beyond $10^{16}$ if it costs 1000. We
repeated our own estimate in this setting. The required error is then the one that the grid
itself makes, about $6h^2$ in three dimensions. At $1\,\mu$s per gate, the crossovers in one and two
dimensions disappear, and the one in three dimensions moves to about $2\times10^{22}$ unknowns.
The sizes in Table~\ref{tab:scaling} therefore hold only for a fixed accuracy. If less
smoothness is assumed and the error is measured in the energy norm, the advantage can begin at
two dimensions~\cite{Deiml2026}.

These crossovers are estimates and should be read with four cautions. First, they extend
measurements from two million unknowns to several billions. Second, the classical time is that
of one core; if a parallel machine is 1000 times faster, $N^\ast$ moves up by a factor of 1500 to 1800. Third, the query count is idealised, and the gate count of the preconditioned
query is our own rough estimate. If it is ten times too low, $N^\ast$ moves up by a factor of about 12,
as the last two columns show. Fourth, the solution of this example is smooth, so that already
a coarse grid gives the mean to 1\%: 961 unknowns are enough in two dimensions and about
30,000 in three. A classical computer solves these in less than a millisecond. A fine grid is
needed only if the data really contain fine details. Our estimate then assumes that the size of
the signal does not change.

\paragraph{Key point.}
In gates, the quantum solver wins on a small group of well-conditioned matrices. In seconds, with
the loading of the data charged, it wins on none of them. For very large problems with a formula, a preconditioner and few
output numbers, a crossover is possible, as long as the accuracy stays
fixed.

\section{Discussion}
\label{sec:discussion}

\paragraph{Why the promise and the measurement differ.}
Three things separate the promise of an exponential speedup from our results. First, the
classical opponent is much stronger than a textbook formula suggests. At the median, a good
choice of the solver saves a factor of at least about 250. Second, many real matrices have large
condition numbers. The median $\kappa$ is almost two million, and the quantum cost grows with this number.
Third, real matrices are data and not formulas, and loading data into a quantum computer in
every query is expensive. None of these points is a weakness of one
particular quantum algorithm. A quantum preconditioner can remove the second one, but so far only for
special problems.

\paragraph{Five questions before expecting a speedup.}
A reader with a linear system in hand may ask the following questions, in this order.
\begin{enumerate}[label=(\arabic*),leftmargin=*,itemsep=1pt]
\item \emph{Do I need the whole solution?} If yes, there is little hope: on elliptic problems,
  no quantum linear solver is then asymptotically faster than multigrid in the worst case
  (Theorem~\ref{thm:dims}(a)).
\item \emph{Are the entries given by a formula?} If they come from a table, every query is
  expensive, and we found no win in seconds on 294 real matrices.
\item \emph{Is the condition number small, or can it be made small on the quantum computer?}
  Among our matrices, 39 of the 46 certain wins in gates have $\kappa<1000$. For elliptic problems on
  regular grids, a quantum preconditioner can do this work.
\item \emph{Is the problem really large, at a fixed accuracy?} Our estimated crossovers begin at
  about $10^8$ unknowns, against a single classical core. They move far away if the accuracy
  must improve with the grid.
\item \emph{Which classical solver is the opponent?} It should be the best available one,
  actually run on the same system.
\end{enumerate}
A problem that passes all five deserves a detailed quantum resource study. We expect
that many systems of today will stop at the first or the second question.

\paragraph{Relation to earlier work.}
Montanaro and Pallister~\cite{Montanaro2016} studied the finite element method in a fixed
dimension and for smooth solutions. An exponential speedup seems possible there, but it becomes
at most a polynomial one when the accuracy is counted too. Our
estimate for the Poisson equation in three dimensions agrees: if the accuracy improves with the
grid, the crossover moves from about $10^9$ to about $10^{22}$ unknowns. Baglio~\cite{Baglio2026} asks our question from the
other side. He gives a test that a user can apply before a quantum algorithm is designed, and
checks it on single problems, for example on 15 power grids. We take one complete collection
and count how often the quantum solver wins. Both works find that
loading the data and reading the answer can cancel the speedup. Our results on the preconditioned solver
add a more hopeful point: with the method of Deiml and Peterseim~\cite{Deiml2026}, the
estimated crossover at a fixed accuracy comes down to sizes that are solved today. Among
all directions which we examined, this one looks the most promising to us.

\subsection{Limitations}
\label{sec:limitations}
\begin{itemize}[leftmargin=*,itemsep=2pt]
\item \emph{The collection.} We started from every matrix that Matrix Market lists, but the collection is old, and
  the 294 matrices that we kept have at most 49,152 unknowns. It is not a random sample of all linear systems. Our
  confidence intervals describe collections of this kind only.
\item \emph{The classical side.} We used widely available solvers on one core. Parallel or
  specialised software would be faster. This would only strengthen the conclusions, and the crossover sizes
  would move further up. For QCD, special multigrid solvers were not run, so some of the 14 wins
  in gates may not last.
\item \emph{The quantum side.} No such quantum computer exists, so all quantum numbers are
  estimates. We cover the open constants by five query models and three gate times. We did not
  model quantum preconditioners for the real matrices, since no efficient one is known to us
  for general stored data.
\item \emph{The circuits.} They are small, and the query inside them is an exact matrix rather
  than a sequence of gates. They therefore test our number of queries, not our number of
  gates.
\item \emph{The right-hand sides.} Matrix Market offers a right-hand side only for some matrices.
  To treat all matrices alike, we generate all right-hand sides ourselves. Section~\ref{sec:robust} and Section~\ref{sec:ccost} show how far this matters.
\end{itemize}

\section{Conclusion}
\label{sec:conclusion}

We asked whether a quantum computer would solve real linear systems faster. To
answer it honestly, we took a complete public collection and explained every exclusion. We ran
the classical solvers instead of quoting formulas for them. And we decided almost every open
choice in favour of the quantum side.

For the 294 systems of the study, the answer is no if time is what counts. With the loading of
the matrix charged, the quantum solver is estimated to be at least 200 times slower on every one
of them. Only if we count gates, and treat a quantum gate like a classical operation, is it
cheaper on 16--17\% of them. The condition number alone already predicts well which matrices
these are.

For the future, there is some hope. A crossover may be reached where five things come together. The entries are given by a formula. A preconditioner works inside the quantum
computer. Only a few numbers are needed as output. The data need a very fine grid, but a fixed accuracy is enough. And there are at least about $10^8$ unknowns. Three tasks follow from this. The gate cost of preconditioned block encodings should
be worked out in detail. Similar constructions should be sought for irregular grids,
and their cost should be studied for strongly varying coefficients. And every new claim of a speedup should be tested against classical
solvers that are really run. A quantum computer does not have to be faster on every linear
system. It is enough to know clearly on which ones it can be.

\backmatter
\bmhead{Acknowledgements}
The authors are grateful to the maintainers of the Matrix Market, SciPy, SuperLU and PyAMG, on which
this study relies.

\section*{Declarations}

\begin{itemize}
\item \textbf{Funding:} No funding was received for this work.
\item \textbf{Competing interests:} The authors have no competing interests to declare
that are relevant to the content of this article.
\item \textbf{Ethics approval and consent:} Not applicable. 
\item \textbf{Data availability:} The matrices are publicly available from the Matrix Market,
\url{https://math.nist.gov/MatrixMarket/}. All results of this study are available at
\url{https://github.com/SymumAust/HHL-work} (folder \texttt{v2/results}) and are archived together with the code.
\item \textbf{Code availability:} All scripts are available at
\url{https://github.com/SymumAust/HHL-work} (folder \texttt{v2}) under the MIT license and are
archived at Zenodo, \url{https://doi.org/10.5281/zenodo.25469333} (version 2.0.1).
\item \textbf{Author contributions:} M.S.H.\ conceived and carried out the study: he
designed the research, assembled the dataset, developed the analysis pipeline,
interpreted the results and wrote the manuscript. M.F.R.\ supervised the initial phase
of the work at SUST, and K.C.\ supervised its continuation at KAIST.
\item \textbf{Use of AI tools:} An AI assistant (Claude, Anthropic) was used in the pipeline analysis, the code, the proofs and draft formatting. The first author validated all computations.
\end{itemize}

\begin{appendices}
\section{Terminology}
\label{app:terms}

This appendix explains the technical terms of the paper in simple words.

\begin{description}[leftmargin=0pt,itemsep=2pt]
\item[Linear system.] A set of equations $Ax=b$: the matrix $A$ and the vector $b$ are
  given, and the vector $x$ is unknown.
\item[Sparse matrix.] A matrix in which almost all entries are zero, so that only the
  nonzero entries need to be stored.
\item[Condition number $\kappa$.] The ratio $\sigma_{\max}/\sigma_{\min}$ of the largest
  to the smallest singular value of $A$. A large $\kappa$ means that small changes in $b$
  can cause large changes in $x$, and that iterative solvers usually need many steps.
\item[Flop.] One floating-point operation, such as one addition or multiplication, on a
  classical computer. We count classical cost in flops.
\item[Krylov solver.] An iterative method, such as CG, MINRES or GMRES, that improves an
  approximate solution step by step using products of $A$ with vectors.
\item[Sparse LU.] A direct method that factorises $A$ into two triangular matrices and
  then solves two easy triangular systems.
\item[Preconditioner.] A cheap transformation that turns a difficult system into an easier
  one with a smaller condition number. Classical iterative solvers use it to save steps. A
  quantum solver can in general profit from it only if matrix and preconditioner are
  block-encoded together.
\item[Plain solver.] In this paper, a quantum linear solver without a preconditioner.
\item[Multigrid.] An iterative method for discretised differential equations that works
  on several grid resolutions at once; for elliptic problems its cost grows only in
  proportion to $N$.
\item[Elliptic problem.] A type of differential equation that describes steady states,
  such as heat distribution or electric potential; the Poisson equation is the standard
  example.
\item[Qubit and quantum state.] A qubit is the basic unit of quantum information. $n$
  qubits hold a state described by $2^n$ amplitudes; a quantum linear solver stores the
  normalised solution $x/\|x\|$ in these amplitudes.
\item[Logical qubit.] A qubit encoded in many physical qubits by quantum error
  correction, so that its errors are negligible. We treat logical qubits as error-free.
\item[Block encoding.] A quantum circuit that contains $A/\alpha$ as one block of a
  larger unitary matrix. It is how a quantum algorithm accesses $A$. The number
  $\alpha\ge\|A\|_2$ scales the matrix down so that it fits. Because of it, the algorithm sees the
  condition number $\ka=\alpha/\sigma_{\min}$, which is at least as large as $\kappa$.
\item[Query.] One use of the block encoding. The number of queries is the main measure
  of the cost of a quantum linear solver.
\item[HHL.] The first quantum linear-system algorithm, by Harrow, Hassidim and Lloyd.
\item[QSVT.] Quantum singular value transformation: a general method that applies a
  polynomial to the singular values of a block-encoded matrix. With a polynomial that
  approximates $1/x$, it solves linear systems.
\item[Amplitude amplification.] A quantum technique that raises the probability that a
  run succeeds, at the cost of repeating parts of the circuit.
\item[Amplitude estimation.] A quantum technique that reads one number from a quantum state.
  For a precision $\delta$ it uses the solver about $1/\delta$ times.
\item[Quantum memory (QRAM).] A device that would look up stored data for many addresses at
  once. None of useful size exists today.
\item[Toffoli gate.] A three-qubit gate. On error-corrected hardware it is usually taken
  to dominate the running time, so it is used to count quantum cost.
\item[Clifford$+T$ circuit.] A circuit built from the standard gates of an error-corrected
  quantum computer. The Clifford gates are cheap and the $T$ gate is expensive, so one counts
  the $T$ gates. A Toffoli gate can be built from Clifford gates and a few $T$ gates.
\item[Overhead factor $\Cq$.] The number of classical flops that one quantum gate is
  assumed to be worth in the gate-level comparison.
\item[Family.] A group of closely related matrices, for example one problem on several
  grids. We count a family, and not each matrix, as one piece of independent evidence.
\item[Bootstrap.] A way to find how uncertain a percentage is: the data are redrawn at
  random many times, and one looks how much the percentage moves. We redraw whole families.
\item[QCD.] Quantum chromodynamics, the theory of the strong nuclear force. Its computer
  simulations solve very many large linear systems.
\item[Trace distance.] A measure of how far apart two quantum states are; zero means
  identical, and one means that a measurement can tell them apart with certainty.
\item[Crossover.] The problem size $N^\ast$ beyond which the quantum algorithm becomes
  faster than the classical one.
\end{description}

\section{Proofs of Lemma~\ref{lem:readout}(i) and Theorem~\ref{thm:dims}(c)}
\label{app:proofs}
Logarithms are to base 2 unless written $\ln$.

\paragraph{Lemma~\ref{lem:readout}(i).}
\emph{Idea.} We build a very large set of sign vectors that are all far apart. Whoever learns the
solution can tell them apart and so gains many bits, but one copy of the state gives only a few.
\emph{Codebook.} Draw $M=2^{cN}$ vectors independently and uniformly from $\{\pm1\}^N$.
For a fixed pair the Hamming distance $H$ is binomial with mean $N/2$, and Hoeffding's
inequality gives $\Pr(|H-N/2|>N/4)\le2e^{-N/8}$. A union bound over fewer than $M^2$
pairs shows that, for any $c<1/(16\ln2)\approx0.090$ and $N$ large enough, some codebook
has all pairwise distances in $[N/4,3N/4]$. For the normalised codewords $u=z/\sqrt N$
this means $\langle u,v\rangle=(N-2H)/N\in[-\tfrac12,\tfrac12]$, so
$\min_\theta\|u-e^{i\theta}v\|_2^2=2-2|\langle u,v\rangle|\ge1$ for $u\ne v$.
\emph{Decoding.} If $\min_\theta\|\tilde x-e^{i\theta}u\|_2<\tfrac12$, the triangle
inequality gives $\min_\phi\|\tilde x-e^{i\phi}v\|_2>\tfrac12$ for every other codeword
$v$, so the codeword nearest to $\tilde x$ up to phase is $u$.
\emph{Information.} Let $X$ be uniform on the codebook and let $Y$ be the outcome of any
measurement, joint or separate, of $|X\rangle^{\otimes m}$. If the estimate meets the
accuracy of item (i) with probability at least $1-p$ for every codeword, decoding
recovers $X$ with error probability at most $p$, and Fano's inequality gives
$I(X;Y)\ge(1-p)\,cN-1$. By Holevo's bound,
$I(X;Y)\le S\bigl(\mathbb E_X|X\rangle\langle X|^{\otimes m}\bigr)\le mn$ with
$n=\lceil\log N\rceil$. Hence $m\ge\bigl((1-p)cN-1\bigr)/\lceil\log N\rceil$; for $p=1/3$
and $c=0.09$ this is $m\ge(0.06N-1)/\lceil\log N\rceil$. The bound is over the worst
codeword, that is, over the worst solution vector. $\square$

\paragraph{Theorem~\ref{thm:dims}(c).}
\emph{Setting.} The argument follows Low et al.~\cite[Sec.~5]{Low2018}, who write $N$ for the
length of the table, our $L$. A table is a string $a=(a_1,\dots,a_L)$ of $L$ entries of $w$
bits; a nonsingular $N\times N$ matrix has $L=\mathrm{nnz}\ge N$ entries. The matrices of the family give
at least $2^{\beta wL}$ different tables. It is not enough to say that almost all of the
$2^{wL}$ strings are expensive, because the matrices of an elliptic problem are only a few of
these strings; we therefore count inside the family. In the example of
Section~\ref{sec:theory}, each face coefficient is itself an off-diagonal entry, so different
coefficients give different tables. A unitary $U$ on $q$ qubits
\emph{implements} $a$ to accuracy $\eta$ if, for every $i$,
$\bigl\|U|i\rangle|0\rangle-|i\rangle|a_i\rangle|g_i\rangle\bigr\|_2<\eta$ for some
normalised work-register state $|g_i\rangle$, which may depend on $i$ and $a$. We
consider unitary Clifford$+T$ circuits without intermediate measurements.
\emph{One circuit, one table.} If $a\ne a'$, they differ at some $i$, and the two target
states are orthogonal, at distance $\sqrt2$. A unitary within $\eta\le1/\sqrt2$ of both
would put them closer than $\sqrt2$, so for $\eta\le1/\sqrt2$ each circuit implements at
most one table. A global phase of $U$ can be absorbed into the states $|g_i\rangle$, so it is enough
to count circuits up to a phase.
\emph{Counting circuits.} Any $q$-qubit Clifford$+T$ circuit with $\Gamma$ $T$ gates can
be written as $C\prod_{j=1}^{\Gamma}e^{-i\pi P_j/8}$ with $C$ a Clifford unitary and each
$P_j$ a signed $q$-qubit Pauli operator. The Clifford group modulo
phases has $2^{q^2+2q}\prod_{j=1}^{q}(4^j-1)\le2^{2q^2+3q}$ elements, and there are
$2\cdot4^q$ signed Paulis, so circuits with at most $\Gamma$ $T$ gates give at most
$(\Gamma+1)\,2^{2q^2+3q}\,2^{(2q+1)\Gamma}$ distinct unitaries. This is a signed version of their count, which uses the $4^q$ unsigned
Paulis.
\emph{Bound.} These implement at most that many of the $2^{\beta wL}$ tables. For all but a
fraction $2^{-g}$ of them to need more than $\Gamma$ $T$ gates, it therefore suffices
that $(2q+1)\Gamma+2q^2+3q+\log(\Gamma+1)\le\beta wL-g$. For the values $\Gamma\le wL$ that
matter below, $\log(\Gamma+1)\le\log(wL+1)$ can be absorbed into $g$, and any table
outside that fraction satisfies
\begin{equation}
\Gamma\;>\;\frac{\beta wL-2q^2-3q-g}{2q+1}
\label{eq:countbound}
\end{equation}
With $q\le c\sqrt{wL}$ and a $g$ that grows without bound but only as $o(\sqrt{wL})$,
Eq.~\eqref{eq:countbound} gives $\Gamma\ge\frac{\beta-2c^2}{2c}\sqrt{wL}\,(1-o(1))$, which is
$\Omega(\sqrt{wL})=\Omega(\sqrt{wN})$ for every $c<\sqrt{\beta/2}$; for the heat-flow example in
three dimensions, $\beta=3/7$, and $c=1/4$ gives $\Gamma\ge0.6\sqrt{wL}$ for large $N$. Because the same circuit is applied at every
query, each query costs at least $\Gamma$ $T$ gates. By definition, a plain solver makes
$Q=\Omega(\ka)=\Omega(N^{2/d})$ queries, so $T_{\mathrm q}\ge Q\Gamma=\Omega(N^{2/d}\sqrt{wN})$.
The bound does not cover circuits with intermediate measurements and classically
controlled gates, nor quantum memories larger than $c\sqrt{wL}$ qubits, which is why the
theorem is stated for this oracle model. The select--swap lookups used in
Section~\ref{sec:time-methods} reach this $\sqrt{wN}$ scaling, up to a constant factor, with about
$\sqrt{wL}$ qubits. $\square$

\section{Sources of the query models}
\label{app:qmodels}
Table~\ref{tab:qsources} gives, for each query model of Section~\ref{sec:qmodels}, the
result it rests on, the quantity that result bounds, how we map our accuracy target onto
it, where it is valid, and, if there is one, a published value that our implementation
(\texttt{v2/quantum.py}) reproduces. Our accuracy target is a trace distance $\eps=10^{-2}$; $\kappa$ is the
condition number of the block-encoded matrix, $\ka$ for models (i)--(iv) and the
condition number of $A$ for model (v). 
The equation numbers of~\cite{Dalzell2024} are those of its
arXiv version~2. Where a choice was open, we took the one that favours
the quantum side. For example, model (iii) uses the smaller count for Hermitian matrices for
every matrix. The two encodings of Section~\ref{sec:qcost} are Lemmas 48 and 50 in the full
version of~\cite{Gilyen2019}.

\begin{table}[h]
\centering
\caption{Query models: source, bounded quantity, substitution, validity and check.}
\label{tab:qsources}
\footnotesize
\setlength{\tabcolsep}{3pt}
\newcolumntype{L}[1]{>{\raggedright\arraybackslash}p{#1}}
\begin{tabular}{L{0.12\linewidth}L{0.15\linewidth}L{0.19\linewidth}L{0.14\linewidth}L{0.12\linewidth}L{0.16\linewidth}}
\toprule
Model & Source & Bounded quantity & Error metric and substitution & Validity & Reproduced value \\
\midrule
(i) idealised & Eq.~\eqref{eq:tqsvt} & queries, all constants one (a model, not a bound) & 2-norm $\eps$, which implies trace distance $\eps$ & all $\kappa$ & -- \\
(ii) tightest proven & \cite{Dalzell2024}, the smaller of Eq.~(48) for Alg.~4 and Eq.~(128) for Alg.~3 & expected calls to $U_A$, $U_A^\dagger$ (and $2Q$ to $U_b$) & trace distance; $\eps_D=\eps$ & Eq.~(48): all $\kappa,\eps$; Eq.~(128): $3\le\kappa\le10^6$ & Eq.~(48) at $\kappa=10^5$, $\eps=10^{-10}$: $80.2\kappa$; his Table~1: $80\kappa$ \\
(iii) proven~\cite{Jennings2025} & \cite{Jennings2025}, Thm.~1 and Eq.~1 & expected block-encoding queries $Q^\ast$ per run, success probability $\ge1/2-\eps_J/4$; Hermitian count $Q^\ast/(1-\eps_J/2)$, general count twice that & 1-norm; $\eps_J=2\eps$ & singular values in $[1/\kappa,1]$ & $\kappa=10^6$, $\eps_J=10^{-10}$: $8.61\times10^8$ (Hermitian), $1.72\times10^9$ (general); their Table~I: the same \\
(iv) known norm & \cite{Dalzell2024}, Sec.~4; \cite{Costa2026} & leading term $\kappa\ln(2\sqrt2/\eps)$, factor $1+O(\eps)$ dropped; needs $\|x\|$ & trace distance; $\eps$ & all $\kappa$ & $5.64\kappa$ at $\eps=10^{-2}$, as stated in~\cite{Costa2026} \\
(v) optimal scaling & \cite{Patel2026}, Thm.~1; \cite{BravoPrieto2026}, Thm.~4 & $\Theta(\kappa\sqrt{s}\log(1/\eps))$ with constants set to one & -- & lower bound: $\kappa\ge31$, $s\ge5$, $\eps\le1/64$ & -- \\
\bottomrule
\end{tabular}
\end{table}

\section{Reproducibility}
\label{app:repro}
All code and all results are available at \url{https://github.com/SymumAust/HHL-work}, in the
folder \texttt{v2}. This pipeline is the result of several rounds of work. We first wrote pilot versions and an earlier version of the study on 305 SuiteSparse matrices, which is kept in the folder \texttt{HHL}. Its numbers differ and are not used in this paper. With the lessons from these rounds, we rewrote the whole pipeline from the beginning. It is now a chain of 14 scripts. Each script does one task and saves its results as files, which the later scripts read. They are run in this order:
\begin{enumerate}[label=\arabic*.,leftmargin=*,itemsep=1pt]
\item \texttt{step1\_download.py}: download all matrices listed by Matrix Market.
\item \texttt{step2\_manifest.py}: keep or exclude each file, with the reason.
\item \texttt{step3\_properties.py}: singular values, matrix class, final study set.
\item \texttt{step4\_classical.py}: cost of every classical solver on every matrix.
\item \texttt{step5\_compare.py}: quantum cost and number of wins.
\item \texttt{step6\_qcd.py}: the closer look at the QCD matrices.
\item \texttt{step7\_wallclock.py}: classical times and estimated quantum times.
\item \texttt{step8\_statistics.py}: families, confidence intervals, prediction.
\item \texttt{step9\_poisson.py}: growing Poisson problems.
\item \texttt{step10\_circuits.py}: simulated QSVT circuits.
\item \texttt{step11\_robustness.py}: other right-hand sides and accuracies.
\item \texttt{step12\_figures.py}: the figures of this paper.
\item \texttt{step13\_check\_paper.py}: compares the numbers in this paper with the results.
\item \texttt{step14\_poisson\_accuracy.py}: How Poisson grid accuracy moves the crossover.
\end{enumerate}
Random right-hand sides use a seed made from the name of the matrix, so the flop counts can
be repeated. Two things can differ somewhat between computers: the counts of BiCGSTAB,
because this method reacts strongly to rounding, and the solvers that are stopped by the
120-second limit. Measured times depend on the computer. Ours is described in
\texttt{v2/results/machine.txt}. The software versions are Python~3.12.3, NumPy~2.5.3,
SciPy~1.18.1, PyAMG~5.3.0, QDLDL~0.1.9, scikit-learn~1.10.0, Qiskit~2.6.3 and pyqsp~0.2.0.

\end{appendices}

\bibliography{refs}


\begin{thebibliography}{29}
\ifx \bisbn   \undefined \def \bisbn  #1{ISBN #1}\fi
\ifx \binits  \undefined \def \binits#1{#1}\fi
\ifx \bauthor  \undefined \def \bauthor#1{#1}\fi
\ifx \batitle  \undefined \def \batitle#1{#1}\fi
\ifx \bjtitle  \undefined \def \bjtitle#1{#1}\fi
\ifx \bvolume  \undefined \def \bvolume#1{\textbf{#1}}\fi
\ifx \byear  \undefined \def \byear#1{#1}\fi
\ifx \bissue  \undefined \def \bissue#1{#1}\fi
\ifx \bfpage  \undefined \def \bfpage#1{#1}\fi
\ifx \blpage  \undefined \def \blpage #1{#1}\fi
\ifx \burl  \undefined \def \burl#1{\textsf{#1}}\fi
\ifx \doiurl  \undefined \def \doiurl#1{\url{https://doi.org/#1}}\fi
\ifx \betal  \undefined \def \betal{\textit{et al.}}\fi
\ifx \binstitute  \undefined \def \binstitute#1{#1}\fi
\ifx \binstitutionaled  \undefined \def \binstitutionaled#1{#1}\fi
\ifx \bctitle  \undefined \def \bctitle#1{#1}\fi
\ifx \beditor  \undefined \def \beditor#1{#1}\fi
\ifx \bpublisher  \undefined \def \bpublisher#1{#1}\fi
\ifx \bbtitle  \undefined \def \bbtitle#1{#1}\fi
\ifx \bedition  \undefined \def \bedition#1{#1}\fi
\ifx \bseriesno  \undefined \def \bseriesno#1{#1}\fi
\ifx \blocation  \undefined \def \blocation#1{#1}\fi
\ifx \bsertitle  \undefined \def \bsertitle#1{#1}\fi
\ifx \bsnm \undefined \def \bsnm#1{#1}\fi
\ifx \bsuffix \undefined \def \bsuffix#1{#1}\fi
\ifx \bparticle \undefined \def \bparticle#1{#1}\fi
\ifx \barticle \undefined \def \barticle#1{#1}\fi
\bibcommenthead
\ifx \bconfdate \undefined \def \bconfdate #1{#1}\fi
\ifx \botherref \undefined \def \botherref #1{#1}\fi
\ifx \url \undefined \def \url#1{\textsf{#1}}\fi
\ifx \bchapter \undefined \def \bchapter#1{#1}\fi
\ifx \bbook \undefined \def \bbook#1{#1}\fi
\ifx \bcomment \undefined \def \bcomment#1{#1}\fi
\ifx \oauthor \undefined \def \oauthor#1{#1}\fi
\ifx \citeauthoryear \undefined \def \citeauthoryear#1{#1}\fi
\ifx \endbibitem  \undefined \def \endbibitem {}\fi
\ifx \bconflocation  \undefined \def \bconflocation#1{#1}\fi
\ifx \arxivurl  \undefined \def \arxivurl#1{\textsf{#1}}\fi
\csname PreBibitemsHook\endcsname

\bibitem[\protect\citeauthoryear{Harrow et~al.}{2009}]{Harrow2009}
\begin{barticle}
\bauthor{\bsnm{Harrow}, \binits{A.W.}},
\bauthor{\bsnm{Hassidim}, \binits{A.}},
\bauthor{\bsnm{Lloyd}, \binits{S.}}:
\batitle{Quantum algorithm for linear systems of equations}.
\bjtitle{Phys. Rev. Lett.}
\bvolume{103}(\bissue{15}),
\bfpage{150502}
(\byear{2009})
\doiurl{10.1103/PhysRevLett.103.150502}
\end{barticle}
\endbibitem

\bibitem[\protect\citeauthoryear{Childs et~al.}{2017}]{Childs2017}
\begin{barticle}
\bauthor{\bsnm{Childs}, \binits{A.M.}},
\bauthor{\bsnm{Kothari}, \binits{R.}},
\bauthor{\bsnm{Somma}, \binits{R.D.}}:
\batitle{Quantum algorithm for systems of linear equations with exponentially
  improved dependence on precision}.
\bjtitle{SIAM J. Comput.}
\bvolume{46}(\bissue{6}),
\bfpage{1920}--\blpage{1950}
(\byear{2017})
\doiurl{10.1137/16M1087072}
\end{barticle}
\endbibitem

\bibitem[\protect\citeauthoryear{Costa et~al.}{2022}]{Costa2022}
\begin{barticle}
\bauthor{\bsnm{Costa}, \binits{P.C.S.}},
\bauthor{\bsnm{An}, \binits{D.}},
\bauthor{\bsnm{Sanders}, \binits{Y.R.}},
\bauthor{\bsnm{Su}, \binits{Y.}},
\bauthor{\bsnm{Babbush}, \binits{R.}},
\bauthor{\bsnm{Berry}, \binits{D.W.}}:
\batitle{Optimal scaling quantum linear-systems solver via discrete adiabatic
  theorem}.
\bjtitle{PRX Quantum}
\bvolume{3}(\bissue{4}),
\bfpage{040303}
(\byear{2022})
\doiurl{10.1103/PRXQuantum.3.040303}
\end{barticle}
\endbibitem

\bibitem[\protect\citeauthoryear{Aaronson}{2015}]{Aaronson2015}
\begin{barticle}
\bauthor{\bsnm{Aaronson}, \binits{S.}}:
\batitle{Read the fine print}.
\bjtitle{Nature Phys.}
\bvolume{11}(\bissue{4}),
\bfpage{291}--\blpage{293}
(\byear{2015})
\end{barticle}
\endbibitem

\bibitem[\protect\citeauthoryear{Scherer et~al.}{2017}]{Scherer2017}
\begin{barticle}
\bauthor{\bsnm{Scherer}, \binits{A.}},
\bauthor{\bsnm{Valiron}, \binits{B.}},
\bauthor{\bsnm{Mau}, \binits{S.-C.}},
\bauthor{\bsnm{Alexander}, \binits{S.}},
\bauthor{\bsnm{{van den Berg}}, \binits{E.}},
\bauthor{\bsnm{Chapuran}, \binits{T.E.}}:
\batitle{Concrete resource analysis of the quantum linear-system algorithm used
  to compute the electromagnetic scattering cross section of a {2D} target}.
\bjtitle{Quantum Inf. Process.}
\bvolume{16}(\bissue{3}),
\bfpage{60}
(\byear{2017})
\end{barticle}
\endbibitem

\bibitem[\protect\citeauthoryear{Tu et~al.}{2025}]{Tu2025}
\begin{botherref}
\oauthor{\bsnm{Tu}, \binits{Y.}},
\oauthor{\bsnm{Dubynskyi}, \binits{M.}},
\oauthor{\bsnm{Chen}, \binits{M.}},
\oauthor{\bsnm{Mohammadisiahroudi}, \binits{M.}},
\oauthor{\bsnm{Riashchentceva}, \binits{E.}},
\oauthor{\bsnm{Cheng}, \binits{J.}},
\oauthor{\bsnm{Ryashchentsev}, \binits{D.}},
\oauthor{\bsnm{Terlaky}, \binits{T.}},
\oauthor{\bsnm{Liu}, \binits{J.}}:
Towards identifying possible fault-tolerant advantage of quantum linear system
  algorithms in terms of space, time and energy.
arXiv:2502.11239
(2025)
\end{botherref}
\endbibitem

\bibitem[\protect\citeauthoryear{Baglio}{2026}]{Baglio2026}
\begin{botherref}
\oauthor{\bsnm{Baglio}, \binits{J.}}:
A size-precision admissibility criterion for quantum advantage in quantum
  linear solvers.
arXiv:2612.18831
(2026)
\end{botherref}
\endbibitem

\bibitem[\protect\citeauthoryear{Lefterovici et~al.}{2026}]{Lefterovici2026}
\begin{barticle}
\bauthor{\bsnm{Lefterovici}, \binits{A.-I.}},
\bauthor{\bsnm{Perk}, \binits{M.}},
\bauthor{\bsnm{Ramacciotti}, \binits{D.}},
\bauthor{\bsnm{Rotundo}, \binits{A.F.}},
\bauthor{\bsnm{Skelton}, \binits{S.E.}},
\bauthor{\bsnm{Steinbach}, \binits{M.}}:
\batitle{Beyond asymptotic scaling: comparing functional quantum linear
  solvers}.
\bjtitle{IEEE Trans. Quantum Eng.}
\bvolume{7},
\bfpage{1}--\blpage{26}
(\byear{2026})
\doiurl{10.1109/TQE.2026.3674210}
\end{barticle}
\endbibitem

\bibitem[\protect\citeauthoryear{Shetty et~al.}{2026}]{Shetty2026}
\begin{barticle}
\bauthor{\bsnm{Shetty}, \binits{D.}},
\bauthor{\bsnm{Dutta}, \binits{S.}},
\bauthor{\bsnm{Chawla}, \binits{P.}},
\bauthor{\bsnm{Jayashankar}, \binits{A.}},
\bauthor{\bsnm{Riu}, \binits{J.}},
\bauthor{\bsnm{Nogu{\'e}}, \binits{J.}},
\bauthor{\bsnm{Sugisaki}, \binits{K.}},
\bauthor{\bsnm{Prasannaa}, \binits{V.S.}}:
\batitle{Assessing advantage from quantum linear solvers for graph-based
  problems}.
\bjtitle{Phys. Rev. A}
\bvolume{113}(\bissue{5}),
\bfpage{052402}
(\byear{2026})
\doiurl{10.1103/7g49-42r6}
\end{barticle}
\endbibitem

\bibitem[\protect\citeauthoryear{Boisvert et~al.}{1997}]{Boisvert1997}
\begin{bchapter}
\bauthor{\bsnm{Boisvert}, \binits{R.F.}},
\bauthor{\bsnm{Pozo}, \binits{R.}},
\bauthor{\bsnm{Remington}, \binits{K.}},
\bauthor{\bsnm{Barrett}, \binits{R.F.}},
\bauthor{\bsnm{Dongarra}, \binits{J.J.}}:
\bctitle{{Matrix Market}: a web resource for test matrix collections}.
In: \beditor{\bsnm{Boisvert}, \binits{R.F.}} (ed.)
\bbtitle{Quality of Numerical Software: Assessment and Enhancement},
pp. \bfpage{125}--\blpage{137}.
\bpublisher{Chapman \& Hall},
\blocation{London}
(\byear{1997})
\end{bchapter}
\endbibitem

\bibitem[\protect\citeauthoryear{Dalzell et~al.}{2025}]{Dalzell2023}
\begin{bbook}
\bauthor{\bsnm{Dalzell}, \binits{A.M.}},
\bauthor{\bsnm{McArdle}, \binits{S.}},
\bauthor{\bsnm{Berta}, \binits{M.}}, \betal:
\bbtitle{Quantum Algorithms: A Survey of Applications and End-to-end
  Complexities}.
\bpublisher{Cambridge University Press},
\blocation{Cambridge}
(\byear{2025}).
\doiurl{10.1017/9781009639651}
\end{bbook}
\endbibitem

\bibitem[\protect\citeauthoryear{Deiml and Peterseim}{2026}]{Deiml2026}
\begin{barticle}
\bauthor{\bsnm{Deiml}, \binits{M.}},
\bauthor{\bsnm{Peterseim}, \binits{D.}}:
\batitle{Quantum realization of the finite element method}.
\bjtitle{Math. Comp.}
\bvolume{95}(\bissue{362}),
\bfpage{2637}--\blpage{2668}
(\byear{2026})
\doiurl{10.1090/mcom/4137}
\end{barticle}
\endbibitem

\bibitem[\protect\citeauthoryear{Low et~al.}{2024}]{Low2018}
\begin{barticle}
\bauthor{\bsnm{Low}, \binits{G.H.}},
\bauthor{\bsnm{Kliuchnikov}, \binits{V.}},
\bauthor{\bsnm{Schaeffer}, \binits{L.}}:
\batitle{Trading {T} gates for dirty qubits in state preparation and unitary
  synthesis}.
\bjtitle{Quantum}
\bvolume{8},
\bfpage{1375}
(\byear{2024})
\doiurl{10.22331/q-2024-06-17-1375}
\end{barticle}
\endbibitem

\bibitem[\protect\citeauthoryear{Brassard et~al.}{2002}]{Brassard2002}
\begin{bchapter}
\bauthor{\bsnm{Brassard}, \binits{G.}},
\bauthor{\bsnm{H{\o}yer}, \binits{P.}},
\bauthor{\bsnm{Mosca}, \binits{M.}},
\bauthor{\bsnm{Tapp}, \binits{A.}}:
\bctitle{Quantum amplitude amplification and estimation}.
In: \bbtitle{Quantum Computation and Information}.
\bsertitle{Contemporary Mathematics},
vol. \bseriesno{305},
pp. \bfpage{53}--\blpage{74}.
\bpublisher{American Mathematical Society},
\blocation{Providence, RI}
(\byear{2002})
\end{bchapter}
\endbibitem

\bibitem[\protect\citeauthoryear{Holevo}{1973}]{Holevo1973}
\begin{barticle}
\bauthor{\bsnm{Holevo}, \binits{A.S.}}:
\batitle{Bounds for the quantity of information transmitted by a quantum
  communication channel}.
\bjtitle{Probl. Inf. Transm.}
\bvolume{9}(\bissue{3}),
\bfpage{177}--\blpage{183}
(\byear{1973})
\end{barticle}
\endbibitem

\bibitem[\protect\citeauthoryear{Dalzell}{2024}]{Dalzell2024}
\begin{botherref}
\oauthor{\bsnm{Dalzell}, \binits{A.M.}}:
A shortcut to an optimal quantum linear system solver.
arXiv:2406.12086
(2024)
\end{botherref}
\endbibitem

\bibitem[\protect\citeauthoryear{Jennings et~al.}{2025}]{Jennings2025}
\begin{barticle}
\bauthor{\bsnm{Jennings}, \binits{D.}},
\bauthor{\bsnm{Lostaglio}, \binits{M.}},
\bauthor{\bsnm{Pallister}, \binits{S.}},
\bauthor{\bsnm{Sornborger}, \binits{A.T.}},
\bauthor{\bsnm{Suba{\c{s}}{\i}}, \binits{Y.}}:
\batitle{Randomized adiabatic quantum linear solver algorithm with optimal
  complexity scaling and detailed running costs}.
\bjtitle{PRX Quantum}
\bvolume{6}(\bissue{4}),
\bfpage{040373}
(\byear{2025})
\doiurl{10.1103/1xkb-22cc}
\end{barticle}
\endbibitem

\bibitem[\protect\citeauthoryear{Costa et~al.}{2026}]{Costa2026}
\begin{botherref}
\oauthor{\bsnm{Costa}, \binits{P.C.S.}},
\oauthor{\bsnm{Dalzell}, \binits{A.M.}},
\oauthor{\bsnm{An}, \binits{D.}},
\oauthor{\bsnm{Berry}, \binits{D.W.}}:
Constant factor analysis of optimal quantum linear solvers in practice.
arXiv:2604.22185
(2026)
\end{botherref}
\endbibitem

\bibitem[\protect\citeauthoryear{{van Apeldoorn}
  et~al.}{2023}]{vanApeldoorn2022}
\begin{bchapter}
\bauthor{\bsnm{{van Apeldoorn}}, \binits{J.}},
\bauthor{\bsnm{Cornelissen}, \binits{A.}},
\bauthor{\bsnm{Gily{\'e}n}, \binits{A.}},
\bauthor{\bsnm{Nannicini}, \binits{G.}}:
\bctitle{Quantum tomography using state-preparation unitaries}.
In: \bbtitle{Proc. 2023 ACM-SIAM Symp. Discrete Algorithms (SODA)},
pp. \bfpage{1265}--\blpage{1318}
(\byear{2023}).
\doiurl{10.1137/1.9781611977554.ch47}
\end{bchapter}
\endbibitem

\bibitem[\protect\citeauthoryear{Brandt}{1977}]{Brandt1977}
\begin{barticle}
\bauthor{\bsnm{Brandt}, \binits{A.}}:
\batitle{Multi-level adaptive solutions to boundary-value problems}.
\bjtitle{Math. Comp.}
\bvolume{31}(\bissue{138}),
\bfpage{333}--\blpage{390}
(\byear{1977})
\doiurl{10.1090/S0025-5718-1977-0431719-X}
\end{barticle}
\endbibitem

\bibitem[\protect\citeauthoryear{Bagherimehrab
  et~al.}{2026}]{Bagherimehrab2026}
\begin{barticle}
\bauthor{\bsnm{Bagherimehrab}, \binits{M.}},
\bauthor{\bsnm{Nakaji}, \binits{K.}},
\bauthor{\bsnm{Wiebe}, \binits{N.}},
\bauthor{\bsnm{Brennen}, \binits{G.K.}},
\bauthor{\bsnm{Sanders}, \binits{B.C.}},
\bauthor{\bsnm{Aspuru-Guzik}, \binits{A.}}:
\batitle{Fast quantum algorithm for differential equations}.
\bjtitle{Phys. Rev. Res.}
\bvolume{8}(\bissue{4}),
\bfpage{043248}
(\byear{2026})
\doiurl{10.1103/2mlq-dbfg}
\end{barticle}
\endbibitem

\bibitem[\protect\citeauthoryear{Saad}{2003}]{Saad2003}
\begin{bbook}
\bauthor{\bsnm{Saad}, \binits{Y.}}:
\bbtitle{Iterative Methods for Sparse Linear Systems},
\bedition{2nd} edn.
\bpublisher{SIAM},
\blocation{Philadelphia}
(\byear{2003}).
\doiurl{10.1137/1.9780898718003}
\end{bbook}
\endbibitem

\bibitem[\protect\citeauthoryear{Li}{2005}]{Li2005}
\begin{barticle}
\bauthor{\bsnm{Li}, \binits{X.S.}}:
\batitle{An overview of {SuperLU}: Algorithms, implementation, and user
  interface}.
\bjtitle{ACM Trans. Math. Softw.}
\bvolume{31}(\bissue{3}),
\bfpage{302}--\blpage{325}
(\byear{2005})
\doiurl{10.1145/1089014.1089017}
\end{barticle}
\endbibitem

\bibitem[\protect\citeauthoryear{Bell et~al.}{2023}]{Bell2022}
\begin{barticle}
\bauthor{\bsnm{Bell}, \binits{N.}},
\bauthor{\bsnm{Olson}, \binits{L.N.}},
\bauthor{\bsnm{Schroder}, \binits{J.}},
\bauthor{\bsnm{Southworth}, \binits{B.}}:
\batitle{{PyAMG}: algebraic multigrid solvers in {Python}}.
\bjtitle{J. Open Source Softw.}
\bvolume{8}(\bissue{87}),
\bfpage{5495}
(\byear{2023})
\doiurl{10.21105/joss.05495}
\end{barticle}
\endbibitem

\bibitem[\protect\citeauthoryear{Gily{\'e}n et~al.}{2019}]{Gilyen2019}
\begin{bchapter}
\bauthor{\bsnm{Gily{\'e}n}, \binits{A.}},
\bauthor{\bsnm{Su}, \binits{Y.}},
\bauthor{\bsnm{Low}, \binits{G.H.}},
\bauthor{\bsnm{Wiebe}, \binits{N.}}:
\bctitle{Quantum singular value transformation and beyond: exponential
  improvements for quantum matrix arithmetics}.
In: \bbtitle{Proc. 51st ACM Symp. Theory of Computing (STOC)},
pp. \bfpage{193}--\blpage{204}
(\byear{2019}).
\doiurl{10.1145/3313276.3316366} .
\bcomment{Full version: arXiv:1806.01838}
\end{bchapter}
\endbibitem

\bibitem[\protect\citeauthoryear{Bravo-Prieto et~al.}{2026}]{BravoPrieto2026}
\begin{botherref}
\oauthor{\bsnm{Bravo-Prieto}, \binits{C.}},
\oauthor{\bsnm{Harrow}, \binits{A.W.}},
\oauthor{\bsnm{Kothari}, \binits{R.}}:
An optimal quantum linear systems algorithm.
arXiv:2609.35660
(2026)
\end{botherref}
\endbibitem

\bibitem[\protect\citeauthoryear{Gidney and Eker{\aa}}{2021}]{Gidney2021}
\begin{barticle}
\bauthor{\bsnm{Gidney}, \binits{C.}},
\bauthor{\bsnm{Eker{\aa}}, \binits{M.}}:
\batitle{How to factor 2048 bit {RSA} integers in 8 hours using 20 million
  noisy qubits}.
\bjtitle{Quantum}
\bvolume{5},
\bfpage{433}
(\byear{2021})
\doiurl{10.22331/q-2021-04-15-433}
\end{barticle}
\endbibitem

\bibitem[\protect\citeauthoryear{Montanaro and Pallister}{2016}]{Montanaro2016}
\begin{barticle}
\bauthor{\bsnm{Montanaro}, \binits{A.}},
\bauthor{\bsnm{Pallister}, \binits{S.}}:
\batitle{Quantum algorithms and the finite element method}.
\bjtitle{Phys. Rev. A}
\bvolume{93}(\bissue{3}),
\bfpage{032324}
(\byear{2016})
\doiurl{10.1103/PhysRevA.93.032324}
\end{barticle}
\endbibitem

\bibitem[\protect\citeauthoryear{Patel}{2026}]{Patel2026}
\begin{botherref}
\oauthor{\bsnm{Patel}, \binits{D.}}:
Optimal joint lower bound for sparse quantum linear system solvers.
arXiv:2609.22445
(2026)
\end{botherref}
\endbibitem

\end{thebibliography}

\end{document}